\documentclass[pra,preprint,showpacs]{revtex4-2}
\usepackage{amsmath,amscd,amsthm,amssymb}
\usepackage{mathrsfs}
\usepackage{graphicx}
\usepackage{epsf,epstopdf}
\usepackage[all]{xy}
\usepackage[unicode=true,pdfusetitle,
  bookmarks=true,bookmarksnumbered=false,bookmarksopen=false,
breaklinks=false,pdfborder={0 0 0},backref=false,colorlinks=false] {hyperref}
\hypersetup{colorlinks=true,linkcolor=myurlcolor,citecolor=myurlcolor,urlcolor=myurlcolor}
\usepackage{graphics,epstopdf,graphicx, amsthm, amsmath, amssymb, times, braket, color, bm}
\usepackage{subcaption}
\usepackage{multirow}

\definecolor{myurlcolor}{rgb}{0,0,0.7}

\theoremstyle{plain}

\providecommand{\theoremname}{Theorem}
\newcommand*{\myproofname}{Proof}

\makeatother

\theoremstyle{definition}

\theoremstyle{remark}

\usepackage{amscd}

\newcommand{\beq}{
\begin{equation}}
  \newcommand{\eeq}{
\end{equation}}
\newcommand{\ba}{
\begin{array}}
  \newcommand{\ea}{
\end{array}}
\newcommand{\bea}{
\begin{eqnarray}}
  \newcommand{\eea}{
\end{eqnarray}}

\begin{document}

\begin{center}
  {\large \sc \bf Selective probabilistic perfect state transfer and realization of
  state-restoring operator}

  \vskip 15pt

  {\large
  E.B.~Fel'dman$^{1}$, I.D. Lazarev$^{1}$, H.-H. Qin$^2$, J.~Wu$^{3,4}$, A.I.~Zenchuk$^{1,*}$}

  \vskip 8pt

  {\it $^1$
    Federal Research Center of Problems of Chemical Physics and Medicinal Chemistry RAS,
  Chernogolovka, Moscow reg., 142432, Russia}.


  {\it $^2$ School of Engineering and Information,
  Hangzhou Dianzi University, Hangzhou 310018, China}

  {\it $^3$ School of Information Engineering, Minnan University of Science and
  Technology, Quanzhou 362700, PR~China}

  {\it $^4$ School of Mathematical Sciences, Zhejiang University, Hangzhou
  310027, PR~China}

  {\it $^*$Corresponding author. E-mail:  zenchuk@itp.ac.ru}

  \vskip 8pt

\end{center}

\begin{abstract}
  We develop the probabilistic perfect state transfer along the spin-1/2 chain based on
  state-restoring and ancilla measurement with certain success probability $p$.
  The  control  at the receiver side allows one to select the required part of the initial
  sender state providing flexibility of  state transfer. State restoring  is arranged by
  the restoring transformation of the extended receiver. We prepare the
  optimization algorithm  with a specific objective function approximating the above
  restoring transformation  by the one-qubit rotations and C-NOTs up to the required
  accuracy, demonstrating the robustness of the state-restoring algorithm with respect
  to perturbations of the restoring operator.
  In this algorithm, we derive the general relation between the derivatives of
  the objective function with respect to optimization parameters introduced through the
  rotation operators and the values of the objective function at shifted parameters.  We
  also derive
  the algebraic relation among the $\lambda$-parameters not equal to each other in
  general.
  The theoretical arguments are verified by numerical
  simulation of the state-transfer and restoring along the 10- and 42-node chains. In
  the latter case, we discuss two methods of increasing {  the parameter
  $\lambda^2$ responsible for the success probability}
  based on the weak end-bonds and on the completely engineered spin chain.
\end{abstract}


\maketitle

\section{Introduction}
The problem of either perfect or high-fidelity state transfer became popular after the
celebrated paper by Bose on state-transfer along the spin-1/2 chain governed by  the
ferromagnetic Heisenberg
interactions \cite{Bose}.  Soon after that, the method of deterministic perfect state
transfer (deterministic PST or DPST) based on specifically engineered spin chain
\cite{CDEL,ACDE,KS}  and high-fidelity state transfer (HFST) based on weak end-bonds
\cite{GKMT,GMT} were proposed.  However, the time interval for state transfer is very
large in the latter case. This interval can be reduced via adjusting the weak end bond
as shown in Refs.~\cite{ZASO,ZASO2}, where stability of  the HFST with
respect to Hamiltonian perturbations was studied.
Further development of DPST  implements  the graph theory
\cite{KS_2022,D_2022,AAJZ,KGA,AK} and properties of orthogonal polynomials \cite{BCDFZ,B_2024}.
There are infinitely many Hamiltonians  that may provide PST, which was shown by
representing the evolution operator providing the PST as a cyclic permutation operator
\cite{KNJ,BNJ}. All these methods require very precise adjusting of coupling constants.

Of special interest is the multi-qubit state transfer.
Using representation of the evolution as a special permutation allows one to organize  the
perfect transfer of multi-excitation states in quantum networks, Ref. \cite{BNJ2011}.
The nearly perfect   arbitrary two-qubit states transfer  using the XX-Hamiltonian with
nearest-neighbor interactions and $z$-directed  local magnetic field applied to the 3rd
and $N-2$ spins is considered in \cite{LAPPP}.
The exchange of a multi-qubit quantum state between two subsystems  through the one-qubit
coupler was demonstrated  in Ref.~\cite{YSZH}.
The perfect transfer of entangled states with the Bell states and multi-qubit $W$ states
as examples was studied  in Ref.~\cite{WXTY}.

Recently, the multi-qubit probabilistic PST (PPST) was proposed \cite{FWZ_Arxive2025}
incorporating the ideas of state-restoring \cite{FZ_2017,FPZ_2021}  together with
measurement of the ancilla state with certain probability of the required output
(success probability).  The success probability must be large enough to provide the
effective state transfer.  This method is not sensitive to particular Hamiltonian with
the only requirement that this Hamiltonian preserves the excitation number in the
system.  PPST is directly applicable to the $k$-excitation state transfer. Transfer of
an arbitrary state is based on its encoding into the $k$-excitation state at the sender
side and then decoding it at the receiver side. { The depth of such
  encoding/decoding algorithms is $O\big(2^{n^{(S)}} (n^{(S)})^2\big)$
  \cite{FWZ_Arxive2025}. However, the $k$-excitation state transfer can be of interest by
itself,  and therefore it is studied below.} Among the $k$-excitation states, the
$1$-excitation states are of special interest. This subspace, together with the 0-excitation
subspace, is used in the above quoted  one-qubit state-transfer algorithms, as
well as in the state-restoring algorithms \cite{FPZ_2024,TZ_2024}.   However, the
1-excitation subspace is a small part of the whole state space in a multi-qubit system.
Therefore, the preferable $k$ {  is about} half of the number of the sender's qubits.

The principal problem of the PPST-algorithm is organizing the large success probability in
ancilla measurement at the last stage of the algorithm. For this purpose, the two-step restoring
algorithm has been proposed in \cite{FWZ_Arxive2025}:
(i)
the success probability  is increased by the special engineering of the evolution Hamiltonian and
(ii)
the success probability is increased by the restoring operator.
Only the weak end-bond approach was used  to increase the success probability in
\cite{FWZ_Arxive2025}. In our paper we propose another approach based on the
completely engineered chain. The arguments are as follows.

By construction, the PPST is an alternative to a completely engineered chain providing the
DPST. The basic disadvantage of DPST is using the nearest-neighbor approximation.  If
this approximation is not applicable, then the DPST is impossible.   However, the PPST
smooths this effect. We propose to implement the nearest-neighbor  coupling constants
found  in Ref.  \cite{CDEL} for the DPST in  the more realistic model with all dipole-dipole
interactions. Of course, the all-node interactions   destroy the DPST for which such
coupling constants
have been found, but still we remain within the framework of the HFST,
which is necessary for achieving the large success probability at the first step of the
restoring algorithm in the PPST. Next, we add the ancilla qubit in the ground state and
implement the algorithm of the PPST. In this way we can reach a significant value for the
success probability. It is  interesting  that the small time-independent deviations of
the values of the coupling constants from the calculated ones do not destroy the HFST,
so that the chain with such deviated coupling constants can be implemented in PPST.   In
view of this remark, it is important that we do not need to know the parameters of the
Hamiltonian in advance for organizing the PPST. We only have to be sure that  the
implemented Hamiltonian preserves the excitation number during evolution. All evolution
parameters  necessary for constructing  the restoring operator  can be found via
performing the probe experiments with a certain set of the basis initial states,
similar to Ref.~\cite{SZ_2016}. { Although this is a resource-consuming
  procedure, it is enough to make such calibration only once for a particular platform.
  Therefore, the resources needed for such experiments should not be included in the
resources of the PPST-algorithm.}

We also have to underline that measurement is widely applicable to various
quantum-information algorithms, such as  teleportation algorithms \cite{Popescu,HHH},
HHL-algorithm for solving linear systems \cite{HHL}, creation of remote entangled states
via a quantum repeater \cite{ZDB}, initial-state preparation \cite{ZYY},
matrix-manipulations \cite{ZQKW_2024,ZBQKW_arXive2024}, control of two-, three- and
multi-level quantum dynamics \cite{PISR,SZPWSR,SPHR,WPRHT,PE}, variational algorithms
for singular value decomposition \cite{WSW,JKC,ZQW_2025} and generalized eigenvalue
calculation \cite{LFYYFZDM}.

In our paper, we  develop the method of multi-qubit PPST and concern two of its aspects. First,
we propose the control of the transferred state allowing selection of  a particular
state-subspace out of superposition state at the receiver side (two possible subspaces
in our example). This is achieved using the special controlling register that determines
which of the restoring operators must be applied to the extended receiver thus
selecting the required part of the transferred superposition state.  {Such
  selection can
  be utilized whenever the particular data must be extracted from the  transferred  data
  set. For instance, the transferred superposition state can  include several matrices
  and the  matrix-manipulation algorithm  selects the  particular matrix for further
calculations.}  Second, we propose the algorithm for preparing the quantum circuit for
the required  restoring operators { preserving the excitation number} using
C-NOTs and one-qubit rotations. This is an
important problem for the implementation  of state restoring algorithm and all algorithms
utilizing it. Recall that the construction of required unitary  operators is a
complicated problem by itself \cite{KChV}. Our algorithm allows such construction up to
a certain accuracy, demonstrating the robustness of the state-restoring algorithm to the
perturbations of the restoring operator.  { It is remarkable that this
  accuracy is related to the accuracy of the rotation angles in one-qubit rotation
  operators and   does not
change the number of operators. As a consequence, increasing the accuracy} does not
affect the depth of the
restoring transformation which is defined { mainly} by the number of
parameters in the restoring
operator. To establish such approximation we use the gradient minimization method
\cite{Khaneja2005,GlaserJPB2011,Fouquieres2011,PechenTannor2011,Lucarelli2018} which
allows one to find the required parameters of the above mentioned one-qubit rotations up to
desired accuracy. A principal feature is that the derivatives of the objective function
(needed for the gradient method)  with respect to  optimization parameters introduced
through the one-qubit rotations can be expressed in terms of the same objective function
with parameters shifted by certain increments. This feature was used in the optimization
procedure in the variational algorithms for calculating singular value decomposition
\cite{WSW,JKC,ZQW_2025} and generalized eigenvalue \cite{LFYYFZDM}.
A similar method for calculating derivatives of Gaussian gates was proposed in Ref. \cite{SBGIK}.
In all those  algorithms, each  optimization parameter appears at most in two rotation
operators of the objective function so that a pair of shifts over $\pm \theta$ is enough
to reach the goal. { The problem of constructing the first- and higher-order
  derivatives in terms of shift-operators is also considered  in
\cite{Crooks,ILY,BC,MBK,WIWL}. }  { As a mathematical addition,} we generalize
relations between derivative and shift operators
to the case when a particular optimization parameter  appears in  arbitrarily many
rotation operators of  the objective function.

The paper is organized as follows. Basic features of the state-restoring algorithm are
recalled in Sec. \ref{Section:restoring}.  Representation of state-restoring operator in
terms of C-NOTs and one-qubit rotations implementing the optimization algorithm is
constructed in Sec. \ref{Section:WW}. Numerical simulation of illustrative examples is
presented in Sec. \ref{Section:num}. Discussion of obtained results is given in
Sec.~\ref{Section:conclusions}. Polynomial relations for $\lambda$-parameters and
analytical calculation of derivatives of the objective function are given in the
Appendix, Sec. \ref{Section:appendix}.

\section{State transfer and restoring}
\label{Section:restoring}
The PPST  considered in
Ref.~\cite{FWZ_Arxive2025} is based on the perfect $k$-excitation state transfer. We
recall its basic steps below.

The three-partite communication line includes the sender $S$, receiver $R$ and the
transmission line $TL$ connecting them.  The numbers of qubits in these three subsystems
are, respectively, $n^{(S)}$, $n^{(R)}=n^{(S)}$ and $n^{(TL)}$, the total number of
qubits in the communication line is $N=n^{(S)}+n^{(R)}+n^{(TL)}$.  Let the  spin
dynamics be described by the Schr\"odinger equation with the Hamiltonian $H$ preserving
the excitation number in the spin chain:
\begin{eqnarray}\label{rho00}
  i \hbar \frac{d}{d t}  |\Psi(t)\rangle&=& H|\Psi(t)\rangle, \;\; [H,I_z]=0,
\end{eqnarray}
where $I_z=\sum_j I_{jz}$ is the $z$-projection of the  total spin momentum {  and
  $I_{jz}$ is the $z$-projection of the $j$th spin momentum, $\hbar$ is the Planck
constant and we set $\hbar=1$.}  Then the evolution of $|\Psi\rangle$ is  as follows:
\begin{eqnarray}\label{evol}
  |\Psi(t)\rangle =V(t)  |\Psi(0)\rangle,\;\;V(t)=e^{-iH t}.
\end{eqnarray}
The excitation  preserving Hamiltonian $H$ and, consequently, the evolution operator $V$
have the block-diagonal structure in the computational basis ordered by the excitation number:
\begin{eqnarray}\label{HV}
  H={\mbox{diag}}(H^{(0)},H^{(1)},\dots,H^{(N)}),\;\;
  V={\mbox{diag}}(V^{(0)},V^{(1)},\dots,V^{(N)}).
\end{eqnarray}
Thus, the blocks $H^{(i)}$ and $V^{(i)}$ operate in the $i$-excitation subspace.
The initial state $|\Psi(0)\rangle$ of the communication line including the sender $S$,
transmission line $TL$ and receiver $R$ has the following structure:
\begin{eqnarray}\label{PsiIn}
  &&
  |\Psi(0)\rangle = |\psi(0)\rangle_S |0\rangle_{TL,R},
\end{eqnarray}
where $ |\psi(0)\rangle_S$ is the initial $k$-excitation  state of the sender $S$ to be
transferred to the receiver $R$.  To write the general structure of this state we
enumerate the basis $k$-excitation states  of the sender as follows:
\begin{eqnarray}\label{setS}
  |\chi_j\rangle, \;\;j=0,\dots,N^{(S)}_k-1, \;\;N^{(S)}_k = \binom{n^{(S)}}k.
\end{eqnarray}
For instance, the basis of the two-excitation subspace in the three qubit subsystem
consists of three vectors: $|\chi_0\rangle = |011\rangle$,  $|\chi_1\rangle =
|101\rangle$, $|\chi_2\rangle = |110\rangle$.
Thus,
\begin{eqnarray}\label{Psik}
  |\psi(0)\rangle_S = \sum_{j=0}^{N^{(S)}_k -1} s_j |\chi_j\rangle_S,
  \;\;\sum_{j=0}^{N^{(S)}_k -1} |s_j|^2=1.
\end{eqnarray}
At some time instant $t_0$ (time instant for state registration) we apply the unitary
transformation $W_{ER}(\varphi)$ to the extended receiver,
\begin{eqnarray}\label{WW}
  W(\varphi)=I_{S,TL'}\otimes W_{ER}(\varphi),
\end{eqnarray}
\begin{eqnarray}\label{Psi0}
  |\Psi(t_0,\varphi)\rangle =W(\varphi)V(t_0)|\Psi(0)\rangle,
\end{eqnarray}
where
$\varphi$ is the list of all parameters in the unitary transformation $W_{ER}$, $TL'$ is
$TL$ without nodes of the extended receiver $ER$. These parameters serve to establish
the desired state restoring.
We require that $W$ preserves the excitation number, i.e.,
\begin{eqnarray}\label{Wcom}
  [W,I_z]=0.
\end{eqnarray}
Then the operators $W_{ER}$ and $W$ have the block-diagonal structure as well,
\begin{eqnarray}\label{WW20}
  &&W_{ER}={\mbox{diag}}(W^{(0)}_{ER},W^{(1)}_{ER},\dots,W^{(n^{(ER)})}_{ER} ),\\\label{WW2}
  &&W={\mbox{diag}}(W^{(0)},W^{(1)},\dots, W^{(N)}).
\end{eqnarray}
The structure of  the  pure state $|\Psi(t_0,\varphi)\rangle$ at some fixed time instant
$t_0$ can be written as follows:
\begin{eqnarray}\label{Phi1}
  |\Phi_1(t_0,\varphi)\rangle\equiv  |\Psi(t_0,\varphi)\rangle = |0\rangle_{S,TL}
  |\psi(t_0,\varphi)\rangle_R + |g_1\rangle,
\end{eqnarray}
where
the first part contains the useful terms,  while the  state $|g_1\rangle$  includes all
the rest terms and it is  called the garbage.   Both parts are not normalized:
$_R\langle \psi |\psi\rangle_R<1$ and $\langle g_1|g_1\rangle <1$. It is important that
the garbage state is orthogonal to the useful part of the superposition state: $\langle
g_1|  \Big(|0\rangle_{S,TL}  |\psi\rangle_R \Big)=0$.
The state of the receiver $|\psi(t_0,\varphi)\rangle_R$ reads (for still arbitrary
parameters $\varphi$)
\begin{eqnarray}\label{rj}
  |\psi(t_0,\varphi)\rangle_R = \sum_{j=0}^{N^{(R)}_k-1} r_j(t_0,\varphi)
  |\chi_j\rangle_R,\;\;   \sum_{j=0}^{N^{(R)}_k-1} |r_j|^2<1,\;\; N^{(R)}_k= \binom{n^{(R)}}{k}.
\end{eqnarray}
The state restoring \cite{FPZ_2021} means finding such  parameters  $\varphi_0$ of the
transformation $W_{ER}(\varphi)$ that  the restored structure of
$|\psi(t_0,\varphi_0)\rangle_R$ has  the form
\begin{eqnarray}\label{restore}
  |\psi(t_0,\varphi_0)\rangle_R  = \sum_{j=0}^{N^{(R)}_k-1}  \lambda_j s_j  |\chi_j\rangle_R,
\end{eqnarray}
i.e., each probability amplitude $r_j$ in Eq.(\ref{rj}) is proportional to the
appropriate probability amplitude $s_j$ with the complex proportionality parameter
$\lambda_j$ independent of the initial sender state (i.e., independent of the parameters
$s_j$, $j=0,\dots, N^{(S)}_k-1$)  \cite{FZ_2017,FPZ_2021}.

In \cite{FWZ_Arxive2025}, for organizing the probabilistic PST we set
$\lambda_j=\lambda>0$ for all $j$. Now we generalize such setting as follows.
Let us separate the whole set of the basis states into two subsets called $M_1$ and
$M_2$, $M_1\cap M_2=\varnothing$,
\begin{eqnarray}\label{superposS}
  |\psi\rangle_S=\sum_{j=0}^{N^{(S)}_k-1} s_j |\chi_j\rangle = \tilde s_1 \sum_{j \in M_1}
  \hat s_j |\chi_j\rangle +  \tilde s_2
  \sum_{j \in M_2} \hat s_j |\chi_j\rangle
\end{eqnarray}
with the following normalization
\begin{eqnarray}
  \sum_{j \in M_l} |\hat s_j|^2 =1, \;\;l=1,2,\;\; |\tilde s_1|^2 +  |\tilde
  s_2|^2=1,\;\; s_j=\tilde s_l \hat s_j,\;\;j\in M_l, \;\; l=1,2.
\end{eqnarray}
While restoring, we  require
\begin{eqnarray}\label{lambda12}
  \lambda_j \tilde s_l = \mu_l, \;\; j\in M_l, \;\;l=1,2.
\end{eqnarray}
Then Eq.(\ref{restore}) yields
\begin{eqnarray}
  |\psi\rangle_R = \mu_1 \sum_{j\in M_1} \hat s_j |\chi_j\rangle  +
  \mu_2 \sum_{j\in M_2} \hat s_j |\chi_j\rangle.
\end{eqnarray}
Now we have two parts in the superposition state of the receiver with the coefficients
$\mu_1$, $\mu_2$ ahead of them.
The next step is  removing the garbage $|g_1\rangle$ from the state $|\Phi_1\rangle$
given in (\ref{Phi1}).

\subsection{Garbage removal}\label{Section:OM}
To label and remove the garbage  $|g_1\rangle$  from  $|\Phi_1\rangle$, given in Eq. (\ref{Phi1}),
we introduce the   projectors
\begin{eqnarray}\label{PRj}
  P_{\tilde R^{(j)}} =|\chi_j\rangle_{\tilde R^{(j)}} \;{_{\tilde
  R^{(j)}}\langle\chi_j|} , \;\; j=0, \dots, N^{(S)}_k-1,
\end{eqnarray}
where $ |\chi_j\rangle_{\tilde R^{(j)}} $ is the tensor product of the $k$ excited
one-qubit  states  from the state  $ |\chi_j\rangle_{R}$.  The subspace of such $k$
excited states is called $\tilde R^{(j)}$. For instance, if  $|\chi_2\rangle=|110\rangle$, then
$|\chi_2\rangle_{\tilde R^{(2)}}=|1\rangle_{R_2} |1\rangle_{R_1}$.
In addition, we introduce the 1-qubit ancilla $B$ in the ground state and  construct the
controlled  operator based on the projectors (\ref{PRj}):
\begin{eqnarray}\label{W1}
  \label{W1RB1}\label{W1B}
  &&
  W^{(1)}_{RB}=\prod_{j=0}^{N^{(S)}_k-1} \Big(P_{\tilde R^{(j)}}   \otimes
  \sigma^{(x)}_{B} +  (I_{\tilde R^{(j)}}-P_{\tilde R^{(j)}}) \otimes I_{B}\Big).
\end{eqnarray}
Applying the operator $W^{(1)}_{RB}$  to $|\Phi_1(t_0,\varphi_0)\rangle |0\rangle_B$ we obtain
\begin{eqnarray}\label{Phi2}
  |\Phi_2\rangle =  W^{(1)}_{RB}|\Phi_1\rangle |0\rangle_B = |0\rangle_{S,TL}
  |\psi(t_0,\varphi_0)\rangle_R |1\rangle_{B}+ |g_2\rangle |0\rangle_B.
\end{eqnarray}
Thus, the useful part of the superposition state is labeled by $|1\rangle_{B}$, while
the garbage is labeled by
$|0\rangle_B$.
{ The depth of the operator $W^{(1)}_{RB}$ is defined {by the number of  the  projectors
  $P_{\tilde R^{(j)}}$  and their depth}  and equals
  \begin{eqnarray}\label{dW1}
    O(k N^{(S)}_k) \stackrel{n^{(S)}\gg 1, k=\lceil n^{(S)}/2\rceil}{=} O(k
    2^{n^{(S)}}/\sqrt{n^{(S)}}) { = O(2^{n^{(S)}} \sqrt{n^{(S)}}),}
  \end{eqnarray}
  where we take into account that  the state $|\chi_j\rangle_{\tilde R^{(j)}}$ includes $k$ excited
  one-qubit states,
  assume that the depth of the controlled operator with $k$ controlling qubits is $O(k)$
  \cite{KChV} and use Stirling's formula for large $n$.
  Now, to remove the garbage, we measure the state of the ancilla $B$ to get the desired
  output $|1\rangle_{B}$ with the success  probability {
    \begin{eqnarray}\label{prob}
      p=|\mu_1|^2+|\mu_2|^2.
    \end{eqnarray}
} }
Then we arrive at the state
\begin{eqnarray}\label{Phi32}
  &&
  |\Phi_3\rangle =
  |0\rangle_{S,TL} |\Psi_{out}\rangle,\\\label{PsiOut0}
  &&
  |\Psi_{out}\rangle =\frac{1}{\sqrt{|\mu_1|^2 + |\mu_2|^2}}\left( \mu_1 \sum_{j\in M_1}
    \hat s_j |\chi_j\rangle  +
  \mu_2 \sum_{j\in M_2} \hat s_j |\chi_j\rangle\right).
\end{eqnarray}

Now we consider  three cases.

1.  {\it Case 1:} {
  \begin{equation}\label{G1}
    \lambda_j =
    \begin{cases}
      \lambda, & j \in M_1, \\
      0, & j \in M_2
    \end{cases}
    \implies
    \begin{cases}
      \mu_1 &= \lambda \tilde{s}_1, \\
      \mu_2 &= 0,
    \end{cases}
    \quad p = \lambda^2 |\tilde{s}_1|^2.
  \end{equation}
} We denote the operator
$W^{(k)}_{ER}$ realizing such restoring by $W^{(k;1)}_{ER}$. Then
\begin{eqnarray}\label{case1}
  |\Psi_{out}\rangle =  \sum_{j\in M_1} \hat s_j |\chi_j\rangle  .
\end{eqnarray}

2. {\it Case 2:}{
  \begin{equation}\label{G2}
    \lambda_j =
    \begin{cases}
      0, & j \in M_1, \\
      \lambda, & j \in M_2
    \end{cases}
    \implies
    \begin{cases}
      \mu_1 = 0, \\
      \mu_2 = \lambda \tilde{s}_2,
    \end{cases}
    \quad p = \lambda^2 |\tilde{s}_2|^2.
  \end{equation}
}
It is similar to
{\it Case 1}; the
restoring operator  $W^{(k)}_{ER}$ is denoted by $W^{(k;2)}_{ER}$  and
\begin{eqnarray}\label{case2}
  |\Psi_{out}\rangle =  \sum_{j\in M_2} \hat s_j |\chi_j\rangle.
\end{eqnarray}

3. {\it Case 3:} {
  \begin{eqnarray}
    \label{G3}
    \lambda_j=\lambda, \;\; j\in M_1\cup M_2,\;\; \mu_l=\lambda \tilde s_l,\;\;
    l=1,2, \;\; p=\lambda^2.
\end{eqnarray}}
We denote the
operator $W^{(k)}_{ER}$ realizing such restoring by $W^{(k;3)}_{ER}$.   Then
\begin{eqnarray}\label{case3}
  |\Psi_{out}\rangle =\tilde s_1  \sum_{j\in M_1} \hat s_j |\chi_j\rangle  +
  \tilde s_2  \sum_{j\in M_2} \hat s_j |\chi_j\rangle =    \sum_{j=0}^{N^{(R)}_k-1}  s_j
  |\chi_j\rangle
  .
\end{eqnarray}
{ We require  reality of $\lambda$  in all {\it Cases 1-3}  without
loss of generality.}
In  {\it Case 3} we deal with the probabilistic $k$-excitation PST
\cite{FWZ_Arxive2025}, while in Cases 1 and 2 we select a particular substate out of the
whole superposition state (\ref{superposS}).
We note that   the parameter $\lambda$ disappears from $|\Psi_{out}\rangle$  in all
three cases due to the normalization condition.

\subsection{Selecting a particular substate of transferred superposition state}
\begin{figure*}[!]
  \centering
  \includegraphics[scale=0.5]{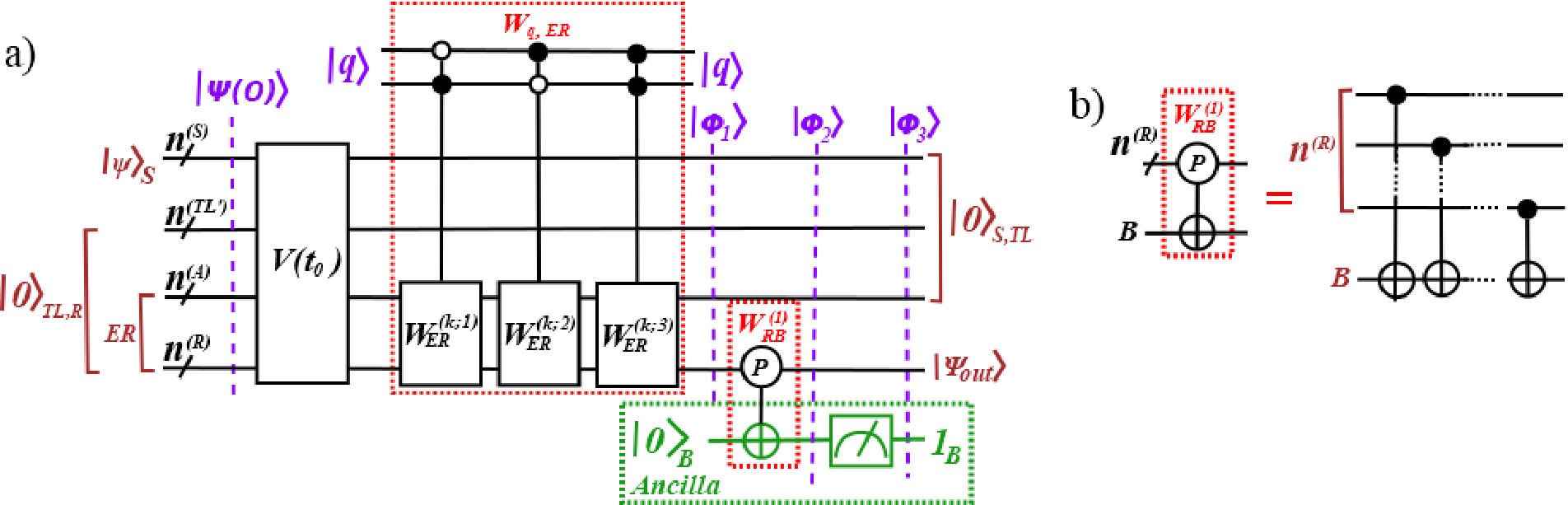} 
  \caption{(a) The circuit for the selective probabilistic  perfect transfer of  an
    arbitrary   $k$-excitation pure state \cite{FWZ_Arxive2025}. Here $|\Psi(0)\rangle$ is
    the initial state (\ref{PsiIn}) with the sender's state (\ref{Psik}),
    $|\Phi_j\rangle$, $j=1,2,3$, are the intermediate states given in Eqs.(\ref{Phi1}),
    (\ref{Phi2}) and  (\ref{Phi32}), the output state $|\Psi_{out}\rangle$ is given in
    Eq.(\ref{PsiOut0}). An example of the circuit  for the controlled operator
    $W^{(1)}_{RB}$  given in Eq.(\ref{W1RB1}) is  shown in  (b)  for the 1-excitation
  state transfer ($k=1$). }
  \label{Fig:1ex}
\end{figure*}

Now we propose a method for selecting the restoring operator $W^{(k;n)}_{ER}$,
$n=1,2,3$, at the receiver side.
For this purpose we include  the two-qubit  controlling  subsystem $q$  at the receiver
side whose state determines which of the above  {\it Cases 1-3}  should be  realized.
The appropriate  controlled operator is as follows:
\begin{eqnarray}\label{Wq}
  &&W_{q,ER} =  CW_{q,ER}^{(3)}  CW_{q,ER}^{(2)}  CW_{q,ER}^{(1)},\\\nonumber
  &&CW_{q,ER}^{(n)}= P^{(n)}_q   \otimes W^{(k;n)}_{ER} +  (I_q-  P^{(n)}_q)
  \otimes  I^{(k)}_{ER},
\end{eqnarray}
where $ I^{(k)}_{ER}$ is the identity matrix applied to the $k$-excitation subspace of
the extended receiver $ER$,  $W^{(k;n)}_{ER}$, $n=1,2,3$, are the unitary
transformations applied  to the $k$-excitation subspace of $ER$ to realize the state
restoring  in {\it Cases 1-3}, and $P^{(n)}_q$ are the  following projectors:
\begin{eqnarray}\label{Pq}
  P^{(1)}_q  = |01\rangle_q \; _q\langle 01|,\;\; P^{(2)}_q  = |10\rangle_q \; _q\langle
  10|, \;\; P^{(3)}_q  = |11\rangle_q \; _q\langle 11|.
\end{eqnarray}
{  The state $|00\rangle_q$ is never used.} The circuit for the algorithm of
the controlled $k$-excitation PST  is shown in Fig.~\ref{Fig:1ex}.
An example of the circuit  for $W^{(1)}_{RB}$ (\ref{W1B}) in the case of  1-excitation
states ($k=1$) is  shown  in Fig.~\ref{Fig:1ex}b.

\section{Representation of restoring operator $W_{ER}$ in terms of one-qubit
rotations and C-NOTs}
\label{Section:WW}
\subsection{Unitary transformation preserving excitation number}

{ The operator $W^{(k)}_{ER}$ of general form can be realized using, for instance, the
algorithms based on the Gray code \cite{BBCDMSSSW,VMS}. }
In this section we follow another way. A particular  realization of the  unitary
operator in terms of  one-qubit rotations and C-NOTs  was proposed  in   \cite{WSW}. Of
course, that operator does not preserve the excitation number in the system.   Now  we
modify the circuit in \cite{WSW} and construct the excitation-preserving operator
$W_{ER}$ based on the excitation preserving two-qubit  operators
$U_{ij}(\alpha,\beta,\gamma)$ applied  to the  $i$th and $j$th qubits \cite{DFZ_2020}:
\begin{eqnarray}\label{Uij}
  U_{ij}(\alpha,\beta,\gamma) =R_{zi}(\alpha) C_{ij} R_{yi}(\beta) C_{ji}
  R_{yi}^\dagger(\beta) C_{ij} R_{zi}(\gamma),\;\;i,j=1,\dots, n^{(ER)}, \;\;i\neq j,
\end{eqnarray}
where $\alpha$, $\beta$ and $\gamma$ are free parameters, $C_{ij}$ is a C-NOT,
\begin{eqnarray}
  C_{ij} = |1\rangle_i\, {_i\langle 1|}\otimes \sigma^{(x)}_j +  |0\rangle_i\,
  {_i\langle 0|}\otimes I_j,
\end{eqnarray}
$\sigma^{(x)}_j$ and  $I_j$ are, respectively, the operator $\sigma^{(x)}$ and identity
operator applied to the $j$th qubit of the extended receiver, $R_{zi}$ and $R_{yi}$ are
$z$- and $y$-rotations of the $i$th qubit of the extended receiver:
\begin{eqnarray}\label{yz}
  R_z(\alpha)=e^{-\frac{i \sigma^{(z)} \alpha}{2}},\;\; R_y(\beta)=e^{-\frac{i
  \sigma^{(y)} \beta}{2}}.
\end{eqnarray}
It is important that formulae (\ref{Uij})-(\ref{yz}) construct the excitation-preserving
operator in the whole state space of the extended receiver without selecting the
particular $k$-excitation block.
Based on the operators $U_{ij}$ in (\ref{Uij}), we construct ${\cal{W}}_{ER}$ acting on
the whole state space of the extended receiver, see Fig.~\ref{Fig:W0}:
\begin{figure*}[!]
  \centering
  \includegraphics[scale=0.4]{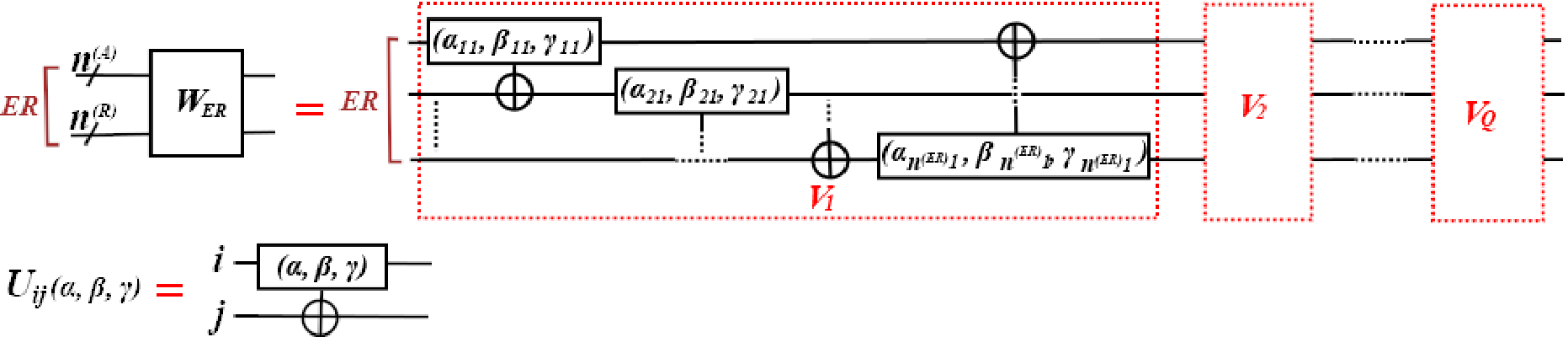} 
  \caption{A particular realization of the  unitary transformation ${\cal{W}}_{ER}$ which
    preserves the excitation number and
    is  represented by Eq.(\ref{WV}). {  The blocks $V_l$ are defined in Eq.(\ref{defV})
  with the operators $U_{ij}$ given in Eq.(\ref{Uij}).} }
  \label{Fig:W0}
\end{figure*}
\begin{eqnarray}\label{WV}
  {\cal{W}}_{ER} =  V_Q\dots V_1,
\end{eqnarray}
where
\begin{eqnarray}\label{defV}
  V_l(\eta,\xi)=\prod_{j=1}^{n^{(ER)}}   U_{j, (j+1\!\!\!\mod{n^{(ER)}})}
  (\alpha_{jl},\beta_{jl},\gamma_{jl}), \;\;l=1,\dots,Q.
\end{eqnarray}
There are $3 Q n^{(ER)}$ real parameters in ${\cal{W}}_{ER}$. To model $N^{(ER)}_k\times
N^{(ER)}_k$ unitary transformation $W_{ER}^{(k)}$ acting on the $k$-excitation subspace
with $(N^{(ER)}_k)^2$ free parameters we require
\begin{eqnarray}\label{QQ}
  Q\ge Q_{min}= \left\lceil \frac{(N^{(ER)}_k)^2}{3 n^{(ER)}}\right
  \rceil,\;\;\;N^{(ER)}_k = \binom{n^{(ER)}}{k}.
\end{eqnarray}
It follows from Eqs. (\ref{Uij}), (\ref{WV}) and (\ref{defV}) that each of  $\alpha$-
and $\gamma$-parameters  appears in one rotation operator in ${\cal{W}}_{ER}$, while
each of $\beta$-parameters  appears in two rotation operators   in
${\cal{W}}_{ER}$. Therefore
we split all the parameters into two   lists:
\begin{eqnarray}\label{varphi1}
  &&
  \eta= \{ \alpha_{jk},\gamma_{jk}: j=1,\dots,n^{(ER)},\; k=1,\dots, Q\},\\\nonumber
  && \xi = \{ \beta_{jk}: j=1,\dots,n^{(ER)},\; k=1,\dots, Q\}.
\end{eqnarray}

The depth of the operator  ${\cal{W}}_{ER}$ follows from Eqs.(\ref{Uij}), (\ref{WV}) and
(\ref{defV}) and equals
\begin{eqnarray}\label{depthW}
  &&
  {\mbox{depth}}({\cal{W}}_{ER})= 7 n^{(ER)} Q\ge 7 n^{(ER)} Q_{min} = \\\nonumber
  &&
  O\Big((N^{(ER)}_k)^2\Big) \stackrel{n^{(ER)}\gg 1, k=\lceil n^{(ER)}/2\rceil }=
  O\Big(2^{2 n^{(ER)}}/n^{(ER)}\Big),
\end{eqnarray}
the latter equality follows from  Stirling's formula and the factor 7 is the number
of operators  in (\ref{Uij}). This depth estimation can be related to the dimensionality
of the receiver (sender) by the inequality derived in \cite{FWZ_Arxive2025}, see
Appendix, Sec.~\ref{Section:A1}, Eq. (\ref{NERNS}).
Then
\begin{eqnarray}\label{depthW2}
  {\mbox{depth}}({\cal{W}}_{ER})\gtrsim  O\Big((N^{(R)}_k)^2\Big)  \stackrel{n^{(R)}\gg 1,
  k=\lceil n^{(R)}/2\rceil }= O\Big(2^{2 n^{(R)}}/n^{(R)}\Big),
\end{eqnarray}
i.e., for the large sender,  the minimal depth of the restoring operator is approximated
by the square of the dimensionality of the sender state-space. Eq.(\ref{depthW2}) is also
the depth-estimation of the controlled restoring operator in (\ref{Wq}).  Comparing this
formula with the depth of the garbage-removal operator (\ref{dW1}) we conclude that the
overall depth of the operators at the receiver side is determined by Eq.(\ref{depthW2}).

Now we select the $k$-excitation block ${\cal{W}}_{ER}^{(k)}$  from the whole operator
${\cal{W}}_{ER}$, equate $W_{ER}^{(k)}={\cal{W}}_{ER}^{(k)}$ and find parameters of
${\cal{W}}_{ER}^{(k)}$ (for brevity, we do not specify {\it Cases 1-3} and  use notations
  $W_{ER}^{(k)}$, ${\cal{W}}_{ER}^{(k)}$ instead of  $W_{ER}^{(k;n)}$,
${\cal{W}}_{ER}^{(k;n)}$ used  in Eq.(\ref{Wq})). This problem can be solved iteratively
using the gradient  optimization method for the objective function
\begin{eqnarray}\label{L}
  &&
  L =\sum_{l,j} \Big|\langle \chi_j | W_{ER}^{(k)}-{\cal{W}}_{ER}^{(k)}|
  \chi_l\rangle\Big|^2 =
  \sum_{l,j} \Big|\langle \chi_j | W_{ER}^{(k)} | \chi_l\rangle - \langle \chi_j
  |{\cal{W}}_{ER}^{(k)}| \chi_l\rangle\Big|^2=\\\nonumber
  &&
  \sum_{l,j}
  \Big(\langle \chi_j | W_{ER}^{(k)} | \chi_l\rangle - \langle \chi_j
  |{\cal{W}}_{ER}^{(k)}| \chi_l\rangle\Big)
  \Big(\langle \chi_j |(W_{ER}^{(k)})^* | \chi_l\rangle - \langle \chi_j
  |({\cal{W}}_{ER}^{(k)})^*| \chi_l\rangle\Big)=
  \sum_{n=0}^2 {\cal{L}}_n,
\end{eqnarray}
where
\begin{eqnarray}
  &&
  {\cal{L}}_0 = \sum_{l,j}
  \langle \chi_j | W_{ER}^{(k)}| \chi_l\rangle  \langle \chi_j | (W_{ER}^{(k)})^* |
  \chi_l\rangle = N^{(ER)}_k,\\\nonumber
  && {\cal{L}}_1= -  \sum_{l,j} \Big(\langle \chi_j |{\cal{W}}_{ER}^{(k)}|
    \chi_l\rangle  \langle \chi_j | (W_{ER}^{(k)})^*| \chi_l\rangle+
    \langle \chi_j | W_{ER}^{(k)}| \chi_l\rangle  \langle \chi_j |
  ({\cal{W}}_{ER}^{(k)})^* | \chi_l\rangle\Big),\\\nonumber
  &&
  {\cal{L}}_2=\sum_{l,j}  \langle \chi_j |{\cal{W}}_{ER}^{(k)}| \chi_l\rangle  \langle
  \chi_j | ({\cal{W}}_{ER}^{(k)})^*| \chi_l\rangle= N^{(ER)}_k,
\end{eqnarray}
and we take into account that the vectors $|\chi_j\rangle$ are real and $ W_{ER}^{(k)}$
and ${\cal{W}}_{ER}^{(k)}$ are unitary matrices. The $\eta$- and $\xi$-parameters do not
appear in ${\cal{L}}_0$ and ${\cal{L}}_2$; they appear, respectively,  one and two
times (in one and two  rotation operators) in ${\cal{L}}_1$.   We note that the objective
function $L$ does not include blocks of ${{W}}_{ER}$ and ${\cal{W}}_{ER}$ other than the
$k$-excitation blocks.

To apply the generic formula (\ref{LL}) (see Appendix, Sec. \ref{Section:A2})
for calculating the
derivative of  the objective function (\ref{L}), we remark that $L$ in  (\ref{L})
includes the terms where the parameters $\eta$ appear one time,  while the parameters
$\xi$ appear two times. There are also  terms without
any parameter  from the lists $\eta$ and $\xi$. Therefore, considering $L(\eta,\xi)$ as
a function of $\eta$-parameters we can write
\begin{eqnarray}\label{eta}
  L(\eta) = L_0+L_1(\eta),\;\; L_0\equiv {\cal{L}}_0 + {\cal{L}}_2,
  \;\;L_1\equiv {\cal{L}}_1.
\end{eqnarray}
System (\ref{eq1}) with non-zero $a^{(k)}_1=1$, $K_k=1$, $l=1$, $n_{max}^{(1)}=0$ yields
the equation
\begin{eqnarray}\label{1aa}
  2 \varkappa_1\sin\frac{\theta_1}{2} - \frac{1}{2} =0.
\end{eqnarray}
Setting $\theta_1=\pi$ we obtain $\varkappa_1=1/4$.
Then, applying formula  (\ref{LL}), we have (we note that  $L(\eta_k^{-\pi},\xi)\neq
-L(\eta_k^{+\pi},\xi)$ because of the terms $L_0$ and  $L_1$ in Eq.(\ref{eta}))
\begin{eqnarray}\label{der}
  \frac{\partial L(\eta,\xi)}{\partial \eta_k}  &=&\frac{1}{4} \Big(L(\eta_k^{+\pi},\xi)
  -  L(\eta_k^{-\pi},\xi) \Big),
\end{eqnarray}
where $\eta_k^{\pm \pi} = \{\eta_1, \dots, \eta_{k-1}, \eta_k \pm \pi, \eta_{k+1},\dots\}$.
Considering $L$ as a function of $\xi$-parameters we can write
\begin{eqnarray}\label{xi}
  L(\xi) = L_0+L_2(\xi),\;\; L_0\equiv {\cal{L}}_0+  {\cal{L}}_2, \;\;L_2\equiv
  {\cal{L}}_1.
\end{eqnarray}
System (\ref{eq1}) with non-zero $a^{(k)}_2=1$, $K_k=1$, $l=2$, $n_{max}^{(2)}=0$ yields
the single  equation
\begin{eqnarray}\label{2aa}
  2  \varkappa_1 \cos\frac{\theta_1}{2}  \sin\frac{\theta_1}{2} - \frac{1}{2} =0.
\end{eqnarray}
Setting $\theta_1=\pi/2$  we obtain $\varkappa_1=1/2$.
Then, applying formula  (\ref{LL}), we have
\begin{eqnarray}\label{der2}
  \frac{\partial L(\eta,\xi)}{\partial \xi_k}  &=& \frac{1}{2}
  \Big(L(\eta,\xi_k^{+\pi/2}) -  L(\eta,\xi_k^{-\pi/2}) \Big),
\end{eqnarray}
where $\xi_k^{\pm \pi/2} = \{\xi_1, \dots, \xi_{k-1}, \xi_k \pm \pi/2, \xi_{k+1},\dots\}$.
Finally, Eq.(\ref{deralp}) yields the following formulae for the new values of the
parameters $\eta$ and $\xi$:
\begin{eqnarray}\label{deretaxi}
  \eta_k \to \eta_k - \delta \frac{\partial L(\eta,\xi)}{\partial \eta_k}, \;\;\xi_k
  \to \xi_k - \delta \frac{\partial L(\eta,\xi)}{\partial \xi_k}
\end{eqnarray}
We set the same  $\delta$  for all parameters $\eta$ and $\xi$. However, $\delta$ can
also be different for each optimization parameter and depend on the optimization step.

\subsection{Realization of controlled operators  $CW^{(n)}_{q,ER}$ in Eq. (\ref{Wq})}
The operators $W^{(k;n)}_{ER}$ included  in  $CW^{(n)}_{q,ER}$ of Eq. (\ref{Wq}) are
controlled by the state of the two-qubit subsystem  $q$.  Replacing the  operators
$W^{(k;n)}_{ER}$ with ${\cal{W}}^{(k;n)}_{ER}$ ,  $n=1,2,3$,
we can detail  the controlled operators $CW^{(n)}_{q,ER}$ in (\ref{Wq}) as follows.

\begin{figure*}[!]
  \centering
  \includegraphics[scale=0.5]{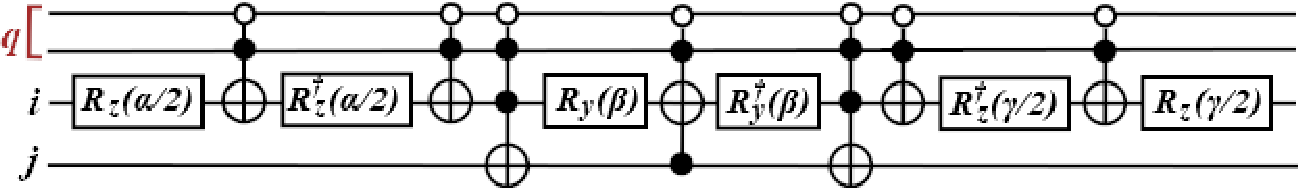} 
  \caption{A particular realization of the controlled transformation  $CU^{(1)}_{q,ij}$
    applied to the $i$th and $j$th qubits of the  extended receiver $ER$ with the
  controlling two-qubit subsystem $q$. }
  \label{Fig:CW}
\end{figure*}

The control of ${\cal{W}}^{(k;n)}_{ER}$ can be established through the control of the
operators $U_{ij}$ with the parameters  $\alpha_{ij}$, $\beta_{ij}$ and $\gamma_{ij}$
optimized in Sec.~\ref{Section:num}, i.e., replacing (\ref{Uij}) with
\begin{eqnarray}\label{Uqij}
  &&
  CU^{(n)}_{q,ij}(\alpha,\beta,\gamma) =\\\nonumber
  &&R_{zi}(\alpha/2) C^{(n)}_{q;i} R^\dagger_{zi}(\alpha/2) C^{(n)}_{q;i}
  C^{(n)}_{qi;j} R_{yi}(\beta) C^{(n)}_{qj;i} R_{yi}^\dagger(\beta) C^{(n)}_{qi;j}
  C^{(n)}_{q;i} R^\dagger_{zi}(\gamma/2) C^{(n)}_{q;i}  R_{zi}(\gamma/2)   ,\\\nonumber
  &&i,j=1,\dots, n^{(ER)}, \;\;i\neq j,\;\;n=1,2,3,
\end{eqnarray}
where
\begin{eqnarray}
  &&C^{(n)}_{q;i} =P^{(n)}_q \otimes  \sigma^{(x)}_i + (I_q-P^{(n)}_q)\otimes
  I_i,\\\nonumber
  &&C^{(n)}_{qi;j} =P^{(n)}_{qi} \otimes  \sigma^{(x)}_j + (I_{qi}-P^{(n)}_{qi})\otimes
  I_j,\\\nonumber
  &&P^{(n)}_{qi} = P^{(n)}_q |1\rangle_i \, _i\langle 1|,\;\; n=1,2,3,
\end{eqnarray}
and the projectors $P^{(n)}_q$, $n=1,2,3$, are defined in (\ref{Pq}).
Then the controlled operators $CW^{(n)}_{q,ER}$ in (\ref{Wq}) can be replaced with
\begin{eqnarray}\label{WV2}
  CW^{(n)}_{q,ER} =  CV^{(n)}_Q\dots CV^{(n)}_1, \;\; n=1,2,3,
\end{eqnarray}
where
\begin{eqnarray}\label{defV2}
  CV^{(n)}_m(\eta,\xi)=\prod_{j=1}^{n^{(ER)}}
  CU^{(n)}_{q,j(j+1\!\!\!\mod{n^{(ER)}})} (\alpha_{jm},\beta_{jm},\gamma_{jm}),
  \;\;m=1,\dots,Q,\;\; n=1,2,3.
\end{eqnarray}
The circuit for  the operator $CU^{(1)}_{q,ij}$ is given in Fig.~\ref{Fig:CW}.

\subsection{Time interval for $k$-excitation PPST}

The time $t^{(PPST)}$, required for transferring  the $k$-excitation state (disregarding
the time of the initial state preparation) is the sum of the time required for state
transfer $t_0$ and the time interval required for the state-restoring. The
latter is defined by the
depth of the state-restoring operator ${\cal{W}}_{ER}$ in (\ref{depthW2}). Assuming that
$t^{(op)}$ is the time required for evaluating a single quantum gate and taking
into account that the postselection with success probability $p$ requires
$O(p^{-1})$ successive  runs of the algorithm we obtain
$\displaystyle
t^{(PPST)} = O\left(\Big(t_0 + \frac{ 2^{2 n^{(S)}}}{n^{(S)}} t^{(op)} \Big)p^{-1}\right)
$.
For $t_0$, we can use the estimation $t_0\sim N/D$ ($D$ is the typical (average) value
  of a coupling
constant) which holds for homogeneous spin chains, where $N$ is the total number of
qubits in the spin chain. The weak end-bond chain (used below in Sec.~\ref{Section:num})
makes $t_0$ longer.  We also can estimate $t^{(op)} \sim \frac{1}{D}$, then
\begin{eqnarray}\label{tPPST}
  t^{(PPST)} = O\left(\Big(N + \frac{2^{2 n^{(S)}}}{n^{(S)}}  \Big)\frac{p^{-1}}{D}\right).
\end{eqnarray}
Thus,   the depth of the restoring operator is non-dominant in the right hand side of
(\ref{tPPST}) if $N\gtrsim  \frac{2^{2 n^{(S)}}}{n^{(S)}}  $. This means that the larger
$S$, the longer the chain should be to make the influence of the restoring operator
non-dominant in the estimation  of $t^{(PPST)}$ in Eq. (\ref{tPPST}).  We
also note that the multiple running requires preparing $O(p^{-1})$ copies of the
state to be transferred, which creates a certain obstacle for the realization of the
algorithm. However, using the technique of high-fidelity state transfer allows one to
significantly increase $p$. In the best possible case when $p$ is close to
1, the number of runs can be just 2. This optimistic case is not considered here
because it requires additional study.

\section{Numerical simulations}
\label{Section:num}
We consider the two-excitation state transfer, $k=2$,  3-qubit sender (receiver), i.e.
{ $n^{(S)}=n^{(R)}=3$,}
$N^{(S)}_2=N^{(R)}_2=3$.
The minimal dimension of the extended receiver  {  $n^{(ER;min)}=4$ in this
case, but we fix  } $n^{(ER)}=5$, i.e.,
$N^{(ER)}_2=10$.
We set $|\chi_0\rangle_R = |110\rangle$,  $|\chi_1\rangle_R = |101\rangle$,
$|\chi_2\rangle_R = |011\rangle$, $M_1 = \{0,1\}$, $M_2=\{2\}$ (we use the mirror
  symmetry  between the sender and receiver, i.e.,
  $|\chi_0\rangle_S = |011\rangle$,  $|\chi_1\rangle_S = |101\rangle$, $|\chi_2\rangle_S =
|110\rangle$).  For three cases from Sec.~\ref{Section:OM} we have:

\noindent
{\it Case 1:}   { $\lambda_0= \lambda_1 = \lambda$, $\mu_1=\lambda
  \tilde s_1$, $\lambda_2=0$,
$\mu_2=0$, $p=\lambda^2|\tilde s_1|^2$,   $\Lambda={\mbox{diag}}(\lambda^2,\lambda^2,0)$.}

\noindent
{\it Case 2:} { $\lambda_0 =\lambda_1 =0$,  $\mu_1=0$,
  $\lambda_2=\lambda$,  $\mu_2=\lambda \tilde s_2$, $p=\lambda^2|\tilde s_2|^2$,
$\Lambda={\mbox{diag}}(0,0,\lambda^2)$.}

\noindent
{\it Case 3:} { $\lambda_0 =\lambda_1=\lambda_2=\lambda$, $\mu_1=
  \lambda \tilde s_1$,
  $\mu_2=\lambda\tilde s_2$, $p=\lambda^2$,
$\Lambda={\mbox{diag}}(\lambda^2,\lambda^2,\lambda^2)$.}

\begin{figure*}[!]
  \centering
  \begin{subfigure}{0.45\textwidth}
    \includegraphics[scale=0.6]{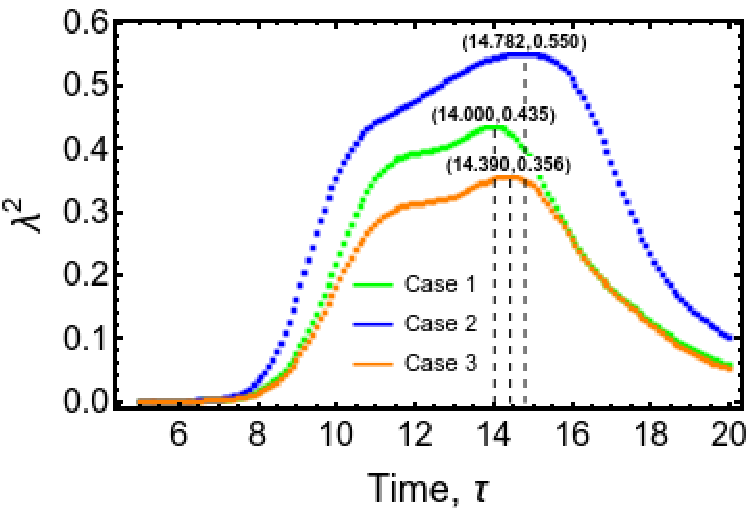} 
    \caption{}
  \end{subfigure}
  \begin{subfigure}{0.45\textwidth}
    \includegraphics[scale=0.6]{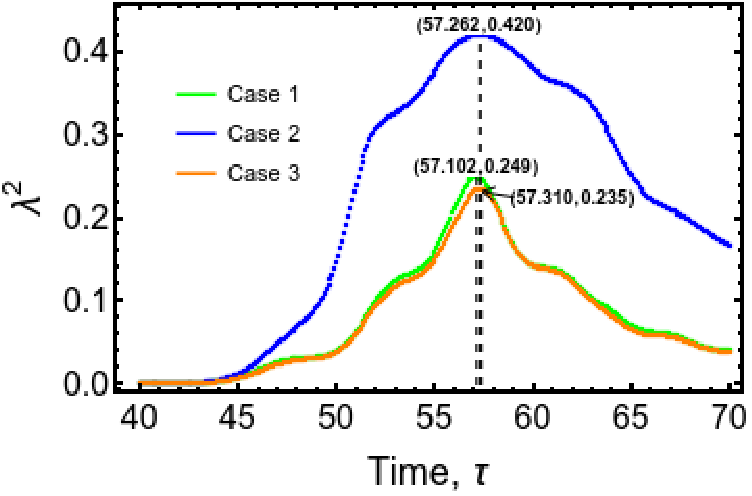} 
    \caption{}
  \end{subfigure}
  \begin{subfigure}{0.45\textwidth}
    \includegraphics[scale=0.6]{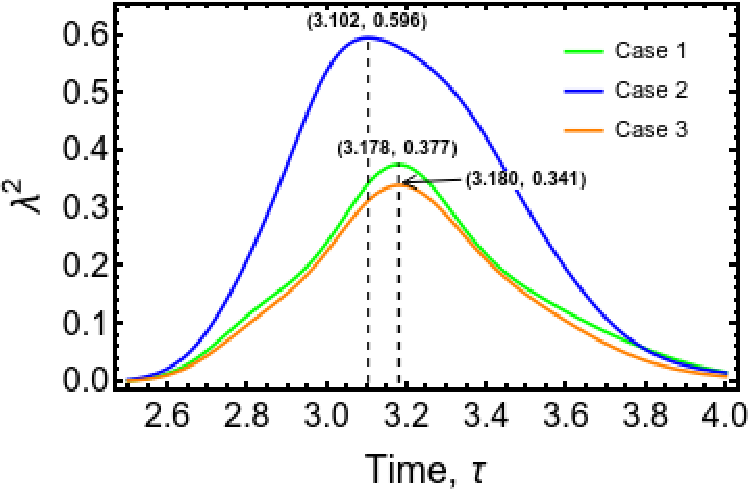} 
    \caption{}
  \end{subfigure}
  \begin{subfigure}{0.45\textwidth}
    \includegraphics[scale=0.6]{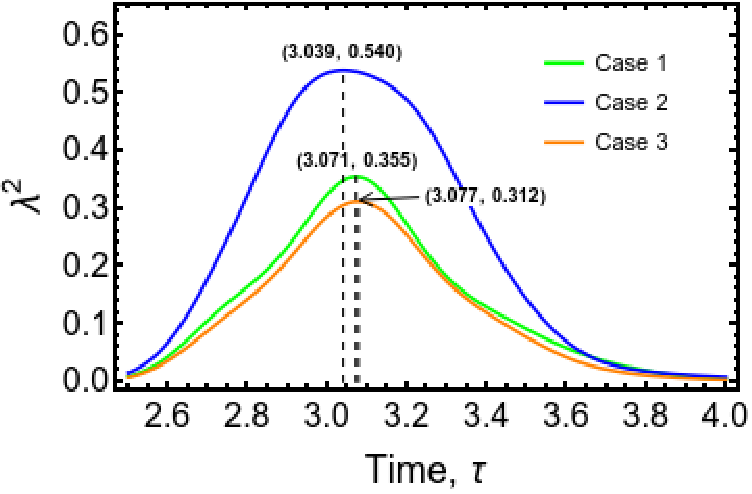} 
    \caption{}
  \end{subfigure}
  \caption{The evolution of the parameter $\lambda^2$ (a) for the chain of $N=10$
    nodes, {\it Chain 1}; (b) for the chain of  $N=42$ nodes with two pairs of adjusted
    end-bonds, {\it Chain 2};  (c) for the chain of  $N=42$ with nearest-neighbor coupling
    constants (\ref{CE}), {\it Chain 3}; (d) for the chain of  $N=42$ with
  nearest-neighbor coupling constants (\ref{CEP}), {\it Chain 4}. }
  \label{Fig:Time}
\end{figure*}

The evolution of the  parameter $\lambda^2$ is shown in Fig.~\ref{Fig:Time} for
four chains:

\noindent
{\it Chain 1:}
The homogeneous $N=10$-node chain;

\noindent
{\it Chain 2:}
The  $N=42$-node chain with two pairs of coupling constants adjusted for maximizing
$\lambda^2$ in Ref.~\cite{FWZ_Arxive2025}, see also \cite{ABCVV}: $D_{1,2} = D_{41,42} =
0.354 D$, $D_{2,3} = D_{40,41} = 0.497 D$;  all other
nearest-neighbor coupling constants equal each other, $D_{i,i+1} = D$, $2 < i < 40$;

\noindent
{\it Chain 3:}
The { nonhomogeneous} $N=42$-node chain with nearest-neighbor coupling
constants determined by the
formula found in Ref.~\cite{CDEL}:
\begin{eqnarray}\label{CE}
  D_{j,j+1} =D \sqrt{j(N-j)},\;\; j=1,\dots,41.
\end{eqnarray}
Other
coupling constants $D_{i,j}$, $|j - i| > 1$ in {\it Chains 2,3}  can be
expressed in terms of
the nearest-neighbor coupling constants for the case of dipole-dipole interactions.

\noindent
{\it Chain 4:}
Chain 3 with randomly perturbed coupling constants
\begin{eqnarray}\label{CEP}
  D_{j,j+1} =D (\sqrt{j(N-j)} + {\cal{P}}_j),\;\; j=1,\dots,41,
\end{eqnarray}
where ${\cal{P}}_j$ is the $j$th element from the list of random numbers
${\cal{P}}=\{ 0.757, 0.511, 0.335, 0.009, $ $0.773, 0.087, 0.579, 0.729, 0.124,
  0.331, 0.604, 0.582, 0.057, 0.17, 0.458, 0.536, 0.394, 0.48, 0.973,$ $
  0.562, 0.715, 0.827, 0.568, 0.042, 0.579, 0.067, 0.377, 0.249, 0.76,
  0.11, 0.499, 0.904, 0.809, 0.869,$ $ 0.645, 0.648, 0.432, 0.473, 0.217,
0.361, 0.816\}$.

The evolution of  $\lambda^2$  for  {\it
Chains 1-4}  and   {\it Cases 1-3}  is shown   in  Fig.~\ref{Fig:Time}.  In
this figure,  $\lambda^2$ is  the minimal root of  polynomial  Eq.
(\ref{detBLG}) supplemented by  one of formulae  (\ref{G1}),   (\ref{G2}),
(\ref{G3}) for, respectively,   {\it Cases 1-3}. We consider the  dimensionless
times $\tau= D_{12} t$,  $\tau= D t$ for {\it Chains} 1 and 2 respectively and  $\tau =D
t$ for {\it Chains} 3 and 4.
The maximal values of $\lambda^2$ and corresponding time instances $\tau_0$ are
collected in Table \ref{Table:1}.  {  For all {\it Chains 1-4}, we observe the
  ordering   $\lambda^2_{Case\; 2} > \lambda^2_{Case\; 1} > \lambda^2_{Case\; 3}$ which
is a consequence of properties of Schur complements, see Appendix, Sec.~\ref{Section:A1}}
\begin{table}
  \begin{tabular}{|c|ccc|ccc|ccc|ccc|}
    \hline
    {\it Chain}, $n$ &\multicolumn{3}{c|}{1}&\multicolumn{3}{c|}{$2$}
    &\multicolumn{3}{c|}{$3$}&\multicolumn{3}{c|}{$4$}\cr
    \hline
    {\it Case}, $n$&1&2&3&1&2&3&1&2&3&1&2&3\cr
    \hline
    $\lambda^2$&0.435&0.550&0.356&0.249&0.420&0.235&0.377&0.596& 0.341&0.355&0.540&0.312\cr
    $\tau_0$  &
    14.000&14.782&14.390&57.102&57.262&57.310&3.178&3.102&3.180&3.071&3.039&3.077
    \cr
    \hline
  \end{tabular}
  \caption{The values of the maximal  parameter $\lambda^2$ and appropriate
    time instants $\tau_0$ for  {\it Cases 1 - 3}  of PPST along  {\it Chains 1-4}.
    { Since the time-scaling is different for  {\it Chains 1,2} and {\it Chains
      3,4}, the comparison of $\tau_0$ between these two pairs of chains is not
      informative.
      For the fixed {\it Chain},  the time $\tau_0$ is almost the same for all three
  {\it Cases}.}}
  \label{Table:1}
\end{table}

To approximate the restoring operators $W^{(2;n)}_{ER}$ by  ${\cal{W}}^{(2;n)}_{ER}$  ,
$n=1,2,3$, we use the gradient method
with
formulae (\ref{der}) and (\ref{der2}) for derivatives of the objective function (\ref{L}).
The objective function $L$ depends on the considered {\it Cases 1-3}. Thus, based on
definition of $L$ in (\ref{L}), we write  for {\it Case $n$}:
\begin{eqnarray}\label{Ln}
  L^{(n)} =\sum_{l,j} \Big|\langle \chi_j | W_{ER}^{(2;n)}-{\cal{W}}_{ER}^{(2;n)}|
  \chi_l\rangle\Big|^2, \;\; n=1,2,3.
\end{eqnarray}
We also consider the perturbation  of the transformation $T$ caused by  the  replacement
of $W^{(2;n)}_{ER}$ with ${\cal{W}}^{(2;n)}_{ER}$.
Let $T^{(n)}_{n_R;j_S} = (W^{(2;n)}_{ER} \hat V)_{n_R j_S}\equiv
\sum_{n_{ER}=0}^{N^{(ER)}_2-1} (W_{ER}^{(2;n)})_{0_A n_{R};n_{ER}} V^{(2)}_{0_S0_{TL'}
n_{ER}; j_S0_{TL}0_R},\;\; n_R = 0,\dots,N^{(R)}_2-1,\;\; j_S = 0,\dots,N^{(S)}_2-1$,
$n=1,2,3$. Here  we use the multi-index notations and  the matrix  $\hat  V$ which  are
defined in Appendix, Sec.~\ref{Section:A1}.
We denote the $T$-operator related to  ${\cal{W}}_{ER}^{(2;n)}$ by  ${\cal{T}}$ and
estimate  the value of the mentioned perturbation  by the
quantity
\begin{eqnarray}\label{deltaT}
  \Delta^{(T;n)} =\sqrt{\frac{\displaystyle\sum_{n_R;j_S}  |T^{(n)}_{n_R;j_S} -
    {\cal{T}}^{(n)}_{n_R;j_S}|^2}{\displaystyle\sum_{n_R;j_S}
  |T^{(n)}_{n_R;j_S}|^2}}, \;\;n=1,2,3,
\end{eqnarray}
Eq. (\ref{QQ}) yields
$Q_{min}= 7$ in this case. However, the optimization algorithm does not converge  for
$Q=Q_{min}$. Therefore,
we take $Q=10$.

All optimizations were performed with \texttt{scipy.optimize.minimize}
(SciPy~1.14~\cite{scipy}), using the unconstrained BFGS method
\cite{NumericalOptimization} with the objective function
and gradient supplied jointly (\texttt{jac=True})
and the tolerance
$\|\nabla L\|_\infty = \max_{k=1,\dots,{P}} \left| \frac{\partial
L}{\partial \alpha_k}
\right| < 10^{-10}$, where { $P=3Q n^{(ER)}$} and  $\alpha$ is the list of all
parameters:
$\alpha=\{\eta,\xi\}$. We use
Eqs.~\eqref{der} and~\eqref{der2} for the first derivatives.

For second-order Newton methods the  Hessian in terms of shifted objective
function  might be useful.
However, the calculation of Hessian requires additional calls for $L$ which makes this
method non-effective. To show this, let us write expressions for the elements of Hessian.
The nondiagonal elements can be calculated by applying the formulae \eqref{der}
and~\eqref{der2} for the first derivative with replacement $L\to \partial L/\partial
{\alpha_k}$ with appropriate $\alpha_k$. In this way we obtain
\begin{align}
  \frac{\partial^{2}L}{\partial\eta_i\,\partial\eta_j}
  &=\tfrac{1}{16}\Big[
    L(\eta_{i,j}^{+\pi,+\pi},\xi)-L(\eta_{i,j}^{+\pi,-\pi},\xi)
  -L(\eta_{i,j}^{-\pi,+\pi},\xi)+L(\eta_{i,j}^{-\pi,-\pi},\xi)\Big],
  \label{hessEtaEta}\\[4pt]
  \frac{\partial^{2}L}{\partial\eta_i\,\partial\xi_j}
  &=\tfrac{1}{8}\Big[
    L(\eta_i^{+\pi},\xi_j^{+\pi/2})-L(\eta_i^{+\pi},\xi_j^{-\pi/2})
  -L(\eta_i^{-\pi},\xi_j^{+\pi/2})+L(\eta_i^{-\pi},\xi_j^{-\pi/2})\Big],
  \label{hessEtaXi}\\[4pt]
  \frac{\partial^{2}L}{\partial\xi_i\,\partial\xi_j}
  &=\tfrac{1}{4}\Big[
    L(\eta,\xi_{i,j}^{+\pi/2,+\pi/2})-L(\eta,\xi_{i,j}^{+\pi/2,-\pi/2})
  -L(\eta,\xi_{i,j}^{-\pi/2,+\pi/2})+L(\eta,\xi_{i,j}^{-\pi/2,-\pi/2})\Big],
  \label{hessXiXi}
\end{align}
where $\eta_{i,j}^{\theta_1,\theta_2} = \eta|_{{\eta_i\to \eta_i
+\theta_1}\atop{\eta_j\to \eta_j +\theta_2}}$,
$\xi_{i,j}^{\theta_1,\theta_2} = \xi|_{{\xi_i\to \xi_i +\theta_1}\atop{\xi_j\to
\xi_j +\theta_2}}$.
For the diagonal elements we can use  formulae (\ref{hessEtaEta}) and (\ref{hessXiXi}) with
$i=j$:
\begin{align}
  \frac{\partial^{2}L}{\partial\eta_i^2}
  &=\tfrac{1}{16}\Big[
  L(\eta_{i}^{+2\pi},\xi)  +  L(\eta_{i}^{-2\pi},\xi) - 2 L(\eta,\xi)\Big]
  =\tfrac{1}{8}\Big[
  L(\eta_{i}^{+2\pi},\xi)   -  L(\eta,\xi)\Big] ,
  \label{hessEta}\\[4pt]
  \frac{\partial^{2}L}{\partial\xi_i^2}
  &=\tfrac{1}{4}\Big[
  L(\eta,\xi_{i}^{+\pi}) +L(\eta,\xi_{i}^{-\pi})   - 2  L(\eta,\xi)\Big]= \tfrac{1}{2}\Big[
  L(\eta,\xi_{i}^{+\pi})   -   L(\eta,\xi)\Big],
  \label{hessXi}
\end{align}

Thus, for the BFGS method, a joint evaluation of
$(L,\nabla L)$ costs $2P+1$ calls of $L$. For $Q=10$, $n^{(ER)}=5$ this is $301$. The
assembly of the full Hessian for a Newton method requires, in addition, $2 P^2
=45000$ calls of $L$.
The exact Hessian is thus analytically accessible, but its assembly is two orders
of magnitude costlier than one joint evaluation of $(L,\nabla L)$. This estimate
does not apply to Newton-CG, which requires only Hessian-vector products at
$O(P)$ cost; the relevant criterion is therefore the total cost needed to reach
the target value $L$. In our numerical experiments, BFGS reached this target in
less wall-clock time than Newton-CG, and we adopted it for all subsequent
optimizations.

\subsection{Analysis of results}
\begin{figure*}[!]
  \centering
  \begin{subfigure}{0.45\textwidth}
    \includegraphics[width=\textwidth]{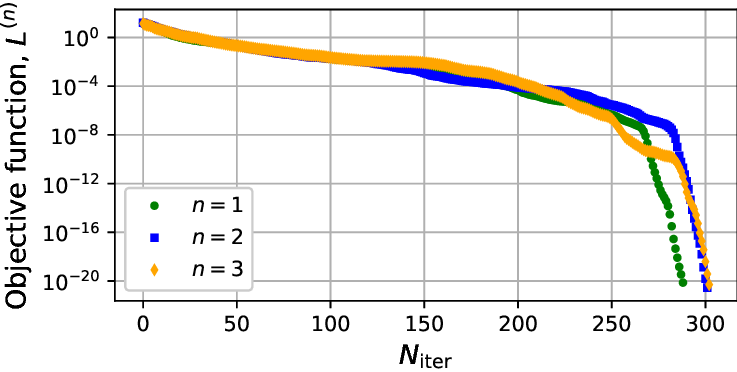} 
    \caption{Chain 1}
  \end{subfigure}
  \begin{subfigure}{0.45\textwidth}
    \includegraphics[width=\textwidth]{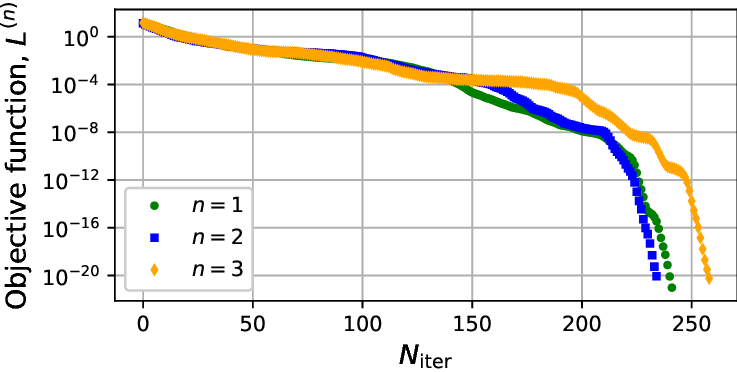} 
    \caption{Chain 2}
  \end{subfigure}
  \begin{subfigure}{0.45\textwidth}
    \includegraphics[width=\textwidth]{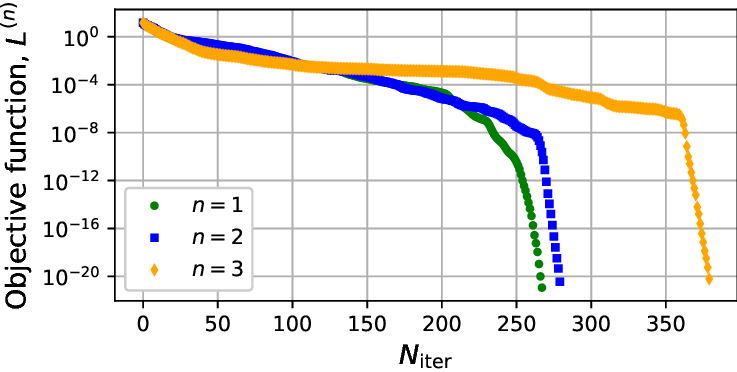} 
    \caption{Chain 3}
  \end{subfigure}
  \begin{subfigure}{0.45\textwidth}
    \includegraphics[width=\textwidth]{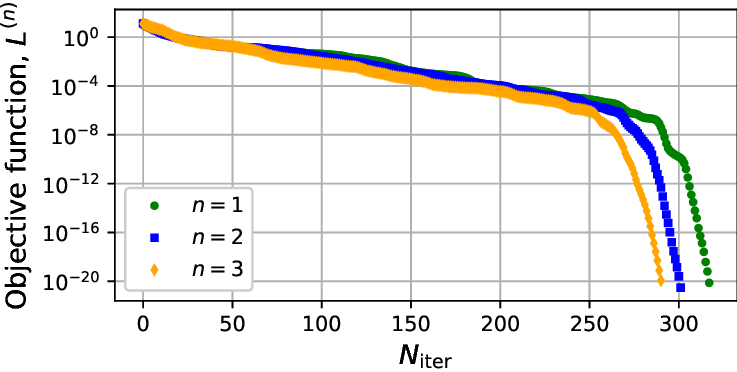} 
    \caption{Chain 4}
  \end{subfigure}
  \caption{Approximation  of the restoring operator $W^{(2;n)}$ by ${\cal{W}}^{(2;n)}$,
    $n=1,2,3$, for {\it Chains 1-4}. Dependence of the
    objective function $L^{(n)}$ (logarithmic scale)  on the iteration number $N_{iter}$.
  }
  \label{Fig:Nit}
\end{figure*}

\begin{figure*}[!]
  \centering
  \begin{subfigure}{0.45\textwidth}
    \includegraphics[width=\textwidth]{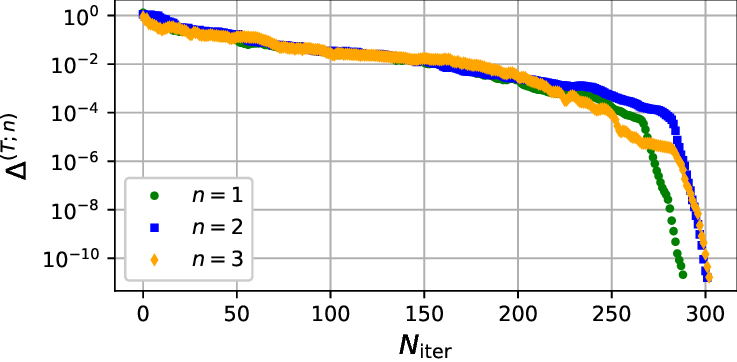} 
    \caption{Chain 1}
  \end{subfigure}
  \begin{subfigure}{0.45\textwidth}
    \includegraphics[width=\textwidth]{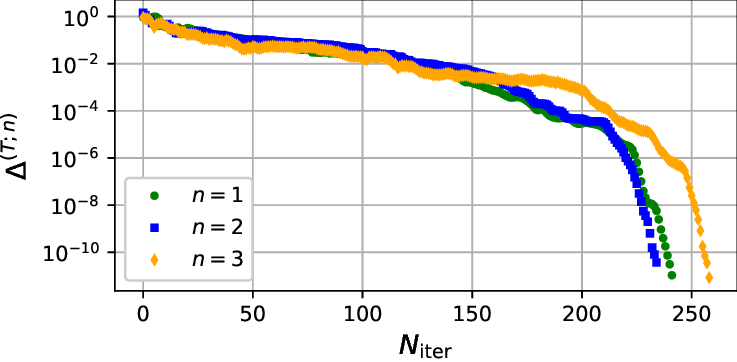} 
    \caption{Chain 2}
  \end{subfigure}
  \begin{subfigure}{0.45\textwidth}
    \includegraphics[width=\textwidth]{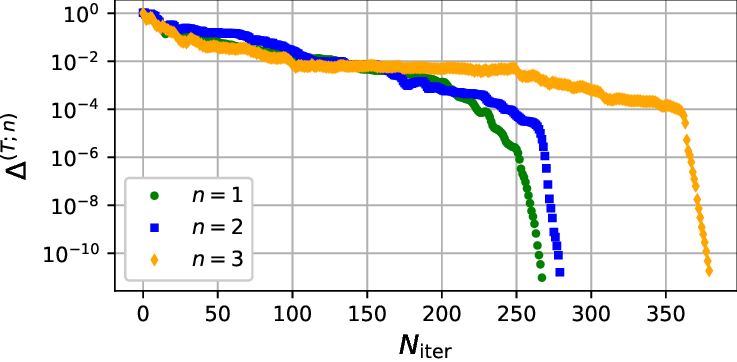} 
    \caption{Chain 3}
  \end{subfigure}
  \begin{subfigure}{0.45\textwidth}
    \includegraphics[width=\textwidth]{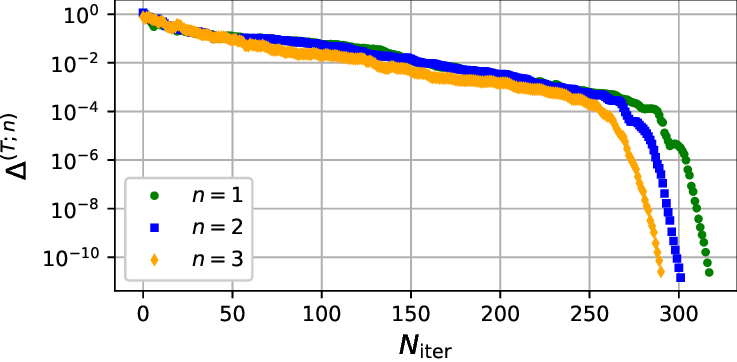}
    \caption{Chain 4}
  \end{subfigure}
  \caption{Approximation  of the restoring operator $W^{(2;n)}$ by ${\cal{W}}^{(2;n)}$,
    $n=1,2,3$, for  {\it Chains 1-4}. Dependence of the quantity  $\Delta^{(T;n)}$
  (logarithmic scale) on the iteration number $N_{iter}$.}
  \label{Fig:Nit42}
\end{figure*}

\begin{figure*}[!]
  \centering
  \begin{subfigure}{0.45\textwidth}
    \includegraphics[width=\textwidth]{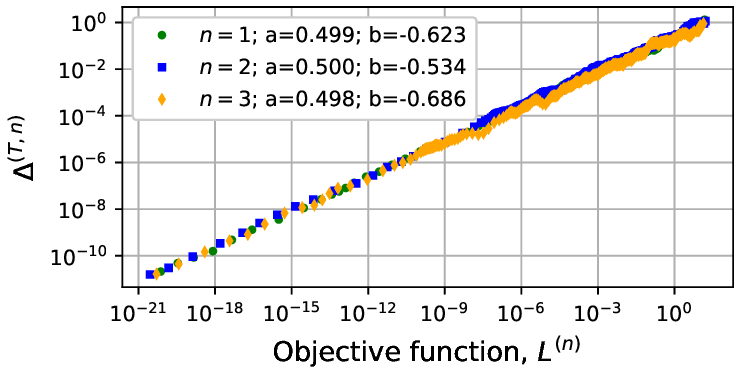} 
    \caption{Chain 1}
  \end{subfigure}
  \begin{subfigure}{0.45\textwidth}
    \includegraphics[width=\textwidth]{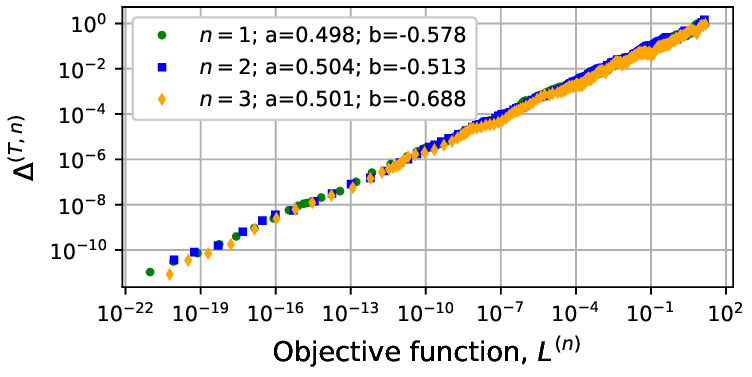} 
    \caption{Chain 2}
  \end{subfigure}
  \begin{subfigure}{0.45\textwidth}
    \includegraphics[width=\textwidth]{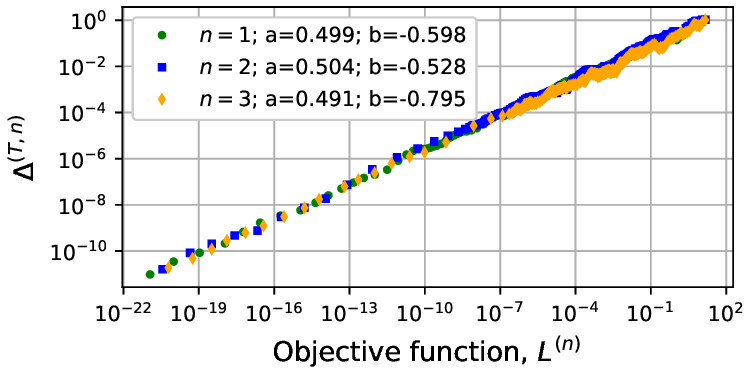} 
    \caption{Chain 3}
  \end{subfigure}
  \begin{subfigure}{0.45\textwidth}
    \includegraphics[width=\textwidth]{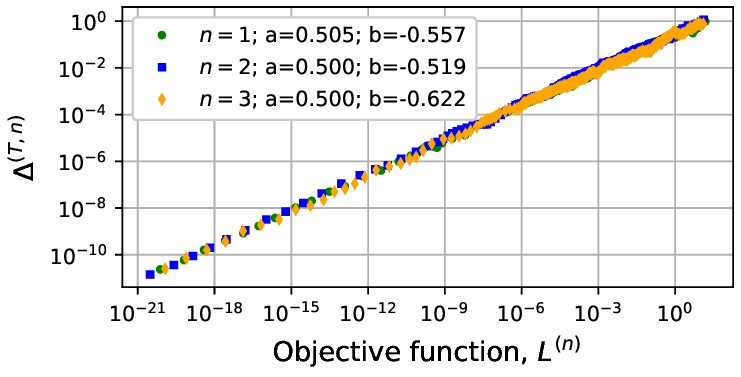} 
    \caption{Chain 4}
  \end{subfigure}
  \caption{Approximation  of the restoring operator $W^{(2;n)}$ by ${\cal{W}}^{(2;n)}$,
    $n=1,2,3$, for {\it Chains 1-4}. The quantity  $\Delta^{(T;n)}$ as a function of
  $L^{(n)}$ (logarithmic scale in both axes).}
  \label{Fig:Nit42E}
\end{figure*}

For all {\it Chains 1-4}, we study the dependence of the  objective function $L^{(n)}$
and quantity $\Delta^{(T;n)}$ on the iteration number $N_{iter}$, as well as the dependence
of $\Delta^{(T;n)}$ on $L^{(n)}$.  Figs.~\ref{Fig:Nit}, \ref{Fig:Nit42} and
\ref{Fig:Nit42E} illustrate, respectively,  the relation between    $L^{(n)}$ and
$N_{iter}$ (semilogarithmic scale),  between  $\Delta^{(T;n)}$ and  $N_{iter}$
(semilogarithmic scale) and between  $\Delta^{(T;n)}$  and $L^{(n)}$  (logarithmic scale).

The dependence $\Delta^{(T;n)}(L)$ in the logarithmic scale (see Fig.~\ref{Fig:Nit42E})
can be approximated by the linear function
\begin{eqnarray}\label{log1}
  \log_{10} \Delta^{(T;n)} = a \log_{10} L^{(n)} + b.
\end{eqnarray}
This means that the convergence of the $L$-approximation causes the convergence of the
approximation
of the $T$-operator.
The parameters $a$ and $b$ shown in Fig. \ref{Fig:Nit42E} for approximation (\ref{log1})
are very close to each other in all panels (a)-(d), which shows that the approximation
accuracy essentially does not depend on a particular chain  and parameter $n$ in the
restoring operator $W^{(2;n)}_{ER}$.

In addition, the similarity of lines in Fig. \ref{Fig:Nit42E}a-d implies that the value of
$L^{(n)}$ can be used to estimate the value of $\Delta^{(T;n)}$ for any restoring operator.

The slope $a=1/2$ in Fig.~\ref{Fig:Nit42E} is not accidental.  Assume
that the error $W^{(n)}_{ER}-{\cal{W}}^{(n)}_{ER}$ is isotropic.
Statistically, isotropy means that the
entries of the error are uncorrelated and equally scaled:
\begin{eqnarray}\label{isoCov}
  \mathbb{E}\Big[(W^{(k;n)}_{ER}-{\cal{W}}^{(k;n)}_{ER})_{ik}
  (W^{(k;n)}_{ER}-{\cal{W}}^{(k;n)}_{ER})_{jl}^*\Big] = \sigma^2  \delta_{ij}\delta_{kl},
\end{eqnarray}
where $\mathbb{E}$  means average over errors (mathematical expectation),  and
$\sigma$ is a real  parameter.
Then Eq.(\ref{L}) yields
$\mathbb{E}\|W^{(k;n)}_{ER}-{\cal{W}}^{(k;n)}_{ER}\|_F^2=\sigma^2 (N^{(ER)}_k)^2 =
L^{(n)}$.
For the numerator in (\ref{deltaT}) we have
\begin{eqnarray}\label{isoAV}
  && \sum_{n_R,j_S} \mathbb{E}\Big|\sum_l
  (W^{(n)}_{ER}-{\cal{W}}^{(n)}_{ER})_{n_R l}\hat V^{(n)}_{lj_S}\Big|^2
  \nonumber\\
  &&= \sum_{n_R,j_S} \sum_l \sigma^2|\hat V^{(n)}_{lj_S}|^2
  = N^{(S)}_k \sigma^2\|\hat V\|_F^2  =\frac{L^{(n)} N^{(R)}_k}{(N^{(ER)}_k)^2} \|\hat
  V^{(n)}\|_F^2.
\end{eqnarray}
Thus the identity above is the isotropic model in expectation, and deviations from
isotropy change only the offset $b$.  Then Eq.~(\ref{deltaT}) yields
\begin{eqnarray}\label{deltaT2}
  \Delta^{(T;n)} \backsimeq \frac{ \sqrt{N^{(S)}_k}}{N^{(ER)}_k}\,
  \frac{\|\hat V^{(n)}\|_F}{\|T^{(n)}\|_F}\sqrt{L^{(n)}}, \;\;n=1,2,3,\;\;
  T^{(n)}=\{T_{n_R;j_S}\}.
\end{eqnarray}
Applying $\log_{10}$ to the left and right  sides of Eq.~(\ref{deltaT2}) we obtain,
see Eq.~(\ref{log1}),
$a_{is}= 1/2$, $\displaystyle b_{is} = \log_{10}  \frac{ \sqrt{N^{(S)}_k}}{N^{(ER)}_k}\,
\frac{\|\hat V^{(n)}\|_F}{\|T^{(n)}\|_F}$.
The values of $b$ and appropriate $b_{is}$ for all lines in Fig. \ref{Fig:Nit42E}  are
collected in Table  \ref{Table:2}.
\begin{table}
  \begin{tabular}{|c|ccc|ccc|ccc|ccc|}
    \hline
    {\it Chain}, $n$ &\multicolumn{3}{c|}{1}&\multicolumn{3}{c|}{$2$}
    &\multicolumn{3}{c|}{$3$}&\multicolumn{3}{c|}{$4$}\cr
    \hline
    {\it Case}, $n$&1&2&3&1&2&3&1&2&3&1&2&3\cr
    \hline
    $b$&         -0.623&-0.534&-0.686&-0.578&-0.513&-0.688&-0.598&-0.528&
    -0.795&-0.557&-0.519&-0.622\cr
    $b_{is}$  &
    -0.607&-0.520&-0.656&-0.595&-0.559&-0.671&-0.590&-0.550&-0.656&-0.587&-0.529&-0.647
    \cr
    \hline
  \end{tabular}
  \caption{  The values of the parameters $b$ and appropriate parameters
  $b_{is}$ in Eq. (\ref{log1}) for {\it Cases 1 - 3} related to {\it Chains 1 - 4} }
  \label{Table:2}
\end{table}

\begin{figure*}[!]
  \centering
  \begin{subfigure}{0.45\textwidth}
    \includegraphics[width=\textwidth]{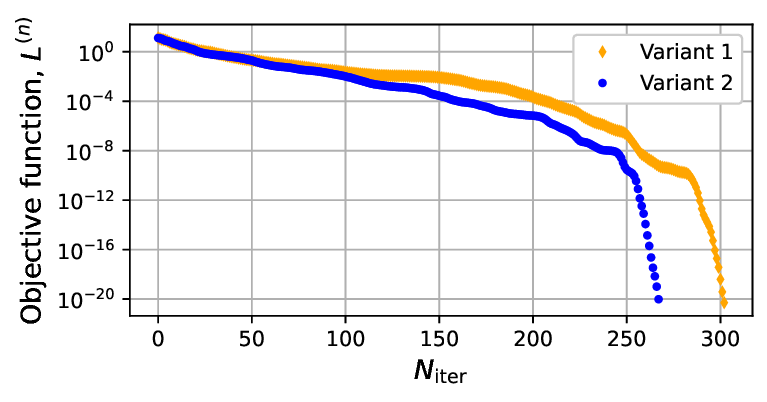} 
    \caption{}
  \end{subfigure}
  \begin{subfigure}{0.45\textwidth}
    \includegraphics[width=\textwidth]{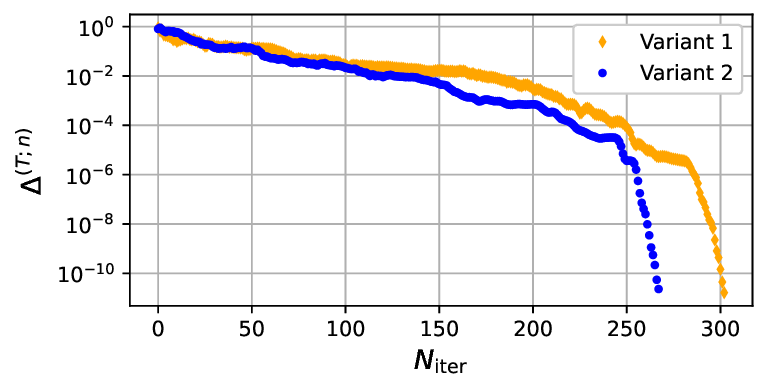}
    \caption{}
  \end{subfigure}
  \begin{subfigure}{0.45\textwidth}
    \includegraphics[width=\textwidth]{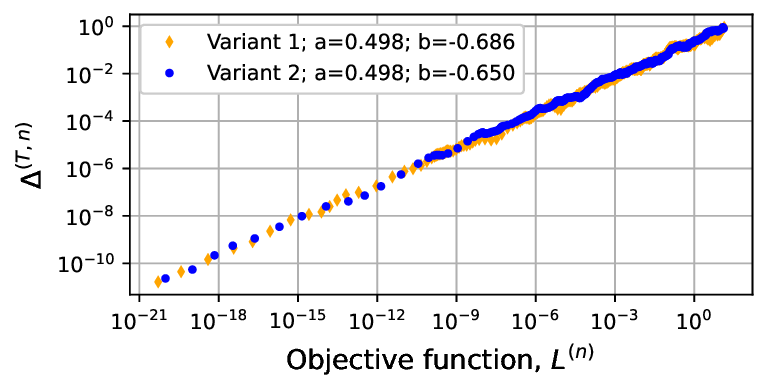} 
    \caption{}
  \end{subfigure}
  \caption{Approximation  of two different unitary transformations $W^{(2;3)}_{ER}$
    ({\it Case 3}) for the $N=10$-node chain ({\it Chain 1}); the first variant
    corresponds to  $W^{(2;3)}_{ER}$  used in Figs. \ref{Fig:Nit}a, \ref{Fig:Nit42}a,
    \ref{Fig:Nit42E}a. (a) Dependence of the objective function $L^{(3)}$ (logarithmic
    scale)  on the iteration number $N_{iter}$;    (b) dependence of the quantity
    $\Delta^{(T;3)}$  (logarithmic scale) on the iteration number $N_{iter}$;  (c) The
    quantity  $\Delta^{(T;3)}$ as a function of $L^{(3)}$ (logarithmic scale in both axes).
  }
  \label{Fig:Nits}
\end{figure*}

Although the value of $\lambda$-parameters is fixed by relations  (\ref{detBLG})
together with one of constraints (\ref{G1}), (\ref{G2}) and (\ref{G3}),
the unitary transformation $W^{(2;n)}$ for each $n$ is not unique as a solution of the
restoring system  (\ref{Wort312zero}) together with the appropriate constraint
(\ref{G1}), (\ref{G2}) or  (\ref{G3}).
To verify the reliability of the optimization  algorithm,
we apply  it  to a different set of unitary transformations $W^{(2;n)}_{ER}$, $n=1,2,3$
(another set of solutions of the mentioned  restoring system)    and obtain very
similar graphs.
For justification,   we  show  approximations of two
different  $W^{(2;3)}_{ER}$ by  the appropriate  ${\cal{W}}^{(2;3)}_{ER}$   for the
transmission line of $N=10$ nodes ({\it Chain 1}),
see Fig.~\ref{Fig:Nits}.
Fig. \ref{Fig:Nits}c shows that the dependences
$\Delta^{(T;n)}(L^{(n)})$ are very close to each other  for both cases and the
parameters $a$ and $b$ are close to those indicated in Fig.~\ref{Fig:Nit42E}. The latter
fact  justifies the above assumption that the value of   $L^{(n)}$ can be used for
prediction of   the value of $\Delta^{(T;n)}$ for any restoring operator, at least,  in
the framework of the considered problem.

\section{Conclusions}
\label{Section:conclusions}

We propose a probabilistic state transfer with multiple choice of the transferred state.
The latter is achieved by introducing an additional controlling subsystem $q$ whose
state selects the particular restoring operator that generates the required
output pure state.

After constructing the restoring operator $W_{ER}^{(k)}$ by solving the restoring
systems, we construct its realization in terms of the one-qubit rotations and C-NOTs.
Such realization approximates the restoring operators up to the required accuracy
characterized by the objective function $L$. The proposed  approximation of
restoring operator  is
valuable not only for our  PPST-algorithm  but also for realizing the restoring
operators in other relevant algorithms, for instance, in  Refs.~\cite{FZ_2017,FPZ_2021}.
For such approximation,  we use the special unitary operators preserving the excitation
number that have been introduced in \cite{DFZ_2020}. For the optimization parameters
introduced through the rotation operators, we derive a general formula expressing the
derivative of the objective function in terms of the shift-operators, which  is placed
in the Appendix as a mathematical addition. This formula depends on the number of times
the particular optimization parameter enters the objective function through the rotation
operators.  To characterize the effectiveness of approximation we introduce the
parameter $\Delta^{(T;n)}$ that detects the deviation of the approximated transfer
operator ${\cal{T}}$ from the required  transfer operator $T$.  We show for the chains
of 10 and 42 nodes that  the logarithm of the
objective function is linearly related to the logarithm of $\Delta^{(T;n)}$ and
parameters of this relation are much the same for all considered simulations.  This fact
allows one to predict the effectiveness $\Delta^{(T;n)}$ by knowing the value of the
objective function.

For the purpose of increasing the success probability in the ancilla measurement we
consider two mechanisms. The first one was used in \cite{FWZ_Arxive2025}; it is based
on the $XX$-chain with specially adjusted two pairs of the end-bonds. The second one
uses a completely engineered $XX$-chain with all-node interactions and  the coupling
constants adjusted for the PST along the XX-chain with nearest-neighbor approximation.

The complexity of the realization of the restoring operator and its influence on the
time-evaluation of the whole PPST is discussed. Since $L$ is a global cost function, for
large $n^{(ER)}$ the optimization may suffer from barren
plateaus~\cite{McClean2018,Cerezo2021}
and other unfavorable landscape features, such as local traps~\cite{Pechen2011}.
A future on-device implementation may benefit from geometry-aware methods
such as the quantum natural gradient~\cite{Stokes2020}
and optimization on complex Stiefel manifolds~\cite{Russkikh2025}.

{\bf Acknowledgments.} The project is supported by the National Natural Science
Foundation of China (Grant No. 12671158). The work was partially funded by a state
task of Russian Fundamental Investigations (State Registration No. 124013000760-0).

{\bf Conflict of Interest statement.} The authors claim that there is no  conflict of interest.

{\bf Data access statement.} All data supporting the research are included in the manuscript.

\section{Appendix}
\label{Section:appendix}
\subsection{Polynomial  relation among  $\lambda$-parameters}
\label{Section:A1}

The polynomial equation for the case $\lambda_j=\lambda>0$ was derived in
\cite{FWZ_Arxive2025}.
Now we  derive the polynomial relation among the different parameters $|\lambda_j|^2$.
For brevity, we do not specify {\it Cases 1-3} in this Appendix and  use notation
$W_{ER}^{(k)}$ instead of  $W_{ER}^{(k;n)}$,
used  in Eq.(\ref{Wq}) for the restoring operator. { We recall that
$n^{(R)}=n^{(S)}$ and $N^{(R)}_k$ = $N^{(S)}_k$ in this paper.}

For convenience, we use the multi-index notations  with subscripts indicating the
appropriate subsystem. For instance, $i_S$ runs the basis states of the subsystem $S$,
$i_{TL}$ runs the basis states of the subsystem $TL$ and so on. Therefore, in the
element of $V$,  $V^{(k)}_{ij}$,  we identify the subscripts $i$ and $j$ with the
multi-indexes as follows:
$i\equiv \{i_Si_{TL}i_R\}$, $j\equiv \{ j_Sj_{TL}j_R\}$, thus
$V_{ij}\equiv V^{(k)}_{i_Si_{TL}i_R; j_Sj_{TL}j_R}$;
in the  element of $W^{(k)}_{ER}$, $(W_{ER}^{(k)})_{nm}$, we  identify the subscripts
$n$ and $m$ with the multi-indexes  as follows: $n\equiv n_{ER} \equiv  \{n_An_R\}$,
$m\equiv m_{ER} \equiv  \{m_Am_R\}$, thus  $(W_{ER}^{(k)})_{nm}\equiv
(W_{ER}^{(k)})_{n_{ER};m_{ER}}\equiv (W_{ER}^{(k)})_{n_An_{R};m_{ER}}\equiv
(W_{ER}^{(k)})_{n_{ER};m_Am_{R}}\equiv (W_{ER}^{(k)})_{n_An_{R};m_Am_{R}} $, because
this operator is applied only to the nodes of the extended receiver and $ER=A\cup R$
($A$ includes the qubits of $ER$ which are not contained in $R$).

We introduce  the  $N^{(ER)}_k\times N^{(R)}_k$ matrix $\hat V$  with the elements $\hat
V_{n_{ER};m_S} = V^{(k)}_{0_S0_{TL'} n_{ER}; m_S0_{TL}0_R}$ and write the restoring
system  (i.e.  the system whose solution provides  structure  (\ref{restore})) in the form
\begin{eqnarray}
  \label{Wort312}
  (W^{(k)}_{ER} \hat V)_{j_{ER} m_S}&=&
  \sum_{n_{ER}=0}^{N^{(ER)}_k-1} (W_{ER}^{(k)})_{j_{ER};n_{ER}} V^{(k)}_{0_S0_{TL'}
  n_{ER}; m_S0_{TL}0_R}
  =
  \lambda_{m_S} \delta_{j_{ER}m_S},\\\nonumber
  &&  j_{ER}=0,\dots,  N^{(ER)}_k-N^{(R)}_k, \;\; m_S=0,\dots,N^{(S)}_k-1.
\end{eqnarray}
Since the range of $m_S$ may not exceed  the range of  $j_{ER}$, we have
\begin{eqnarray}\label{NERNS}
  N^{(ER)}_k \ge 2 N^{(R)}_k -1,
\end{eqnarray}
In system (\ref{Wort312}), equations with $j_{ER} = m_S$ are definitions of
$\lambda_{m_S}$:
\begin{eqnarray}
  \label{Wort312lam}
  \lambda_{m_S} &=&
  \sum_{n_{ER}=0}^{N^{(ER)}_k-1} (W_{ER}^{(k)})_{0_Am_S;n_{ER}} V^{(k)}_{0_S0_{TL'}
  n_{ER}; m_S0_{TL}0_R},\;\;\;  m_S=0,\dots,N^{(S)}_k-1,
\end{eqnarray}
while  equations with $j_{ER} \neq m_S$  must be solved for the parameters of the
unitary transformation $W_{ER}^{(k)}$:
\begin{eqnarray}
  \label{Wort312zero}
  &&
  \sum_{n_{ER}=0}^{N^{(ER)}_k-1} (W_{ER}^{(k)})_{j_{ER};n_{ER}} V^{(k)}_{0_S0_{TL'}
  n_{ER}; m_S0_{TL}0_R}
  =0,\\\nonumber
  &&
  j_{ER} \neq m_S,\;\;  j_{ER}=0,\dots,  N^{(ER)}_k-N^{(R)}_k, \;\;
  m_S=0,\dots,N^{(S)}_k-1.
\end{eqnarray}

Now we  derive the polynomial equation relating different parameters
$\lambda_{m_S}$  and justify the upper value  for $j_{ER}$ in  Eq.~(\ref{Wort312}).

{\bf Proposition 1.} If the restoring system (\ref{Wort312}) with the unitary
$W^{(k)}_{ER}$ has a solution and condition (\ref{NERNS}) is satisfied,
then the parameters $|\lambda_j|^2$ are related by the $N^{(S)}_k$-order
polynomial equation
\begin{eqnarray}\label{detBLG}
  {\mbox{det}}(B-\Lambda)=0, \;\; B= \hat V^\dagger \hat V,
\end{eqnarray}
where
\begin{eqnarray}\label{LambdaM}
  \Lambda={\mbox{diag}} (|\lambda_0|^2,\dots, |\lambda_{N^{(R)}_k-1}|^2).
\end{eqnarray}

{\it Proof.}
Let us denote  the rows of the unitary matrix $W_{ER}^{(k)}$  and  the columns
of the matrix
$\hat V$  by, respectively,  $a_j$, $j=0,\dots,N^{(ER)}_k-1$,  and  $b_j$,
$j=0,\dots,N^{(R)}_k-1$. { In addition, the unitarity condition means  $a_i
a^\dagger_j = \delta_{ij}$}.
Then  restoring system (\ref{Wort312})
can be written as
\begin{eqnarray}\label{ab}
  a_i b_{j_R}=\lambda_{j_R} \delta_{ij_R},\;\;  j_R=0,\dots,N^{(R)}_k-1,\;\; i=0,\dots,
  N^{(ER)}_k-N^{(R)}_k.
\end{eqnarray}
Eq.(\ref{ab})  prescribes the following expansion for $b_j$:
\begin{eqnarray}\label{rel11}
  b_j =\lambda_j a_j^\dagger+   \sum_{l=N^{(ER)}_k-N^{(R)}_k+1}^{N^{(ER)}_k-1}
  \alpha_{jl} a_l^\dagger ,\;\; j=0,\dots,N^{(R)}_k-1.
\end{eqnarray}
System (\ref{rel11}) includes  $N^{(R)}_k$ equations, the sum in the right
hand side contains $N^{(R)}_k-1$ terms and there is no overlap in ranges of $j$ and $l$.
The latter is provided by inequality (\ref{NERNS}) and the upper value of the index
$j_{ER}$ in  Eq.~(\ref{Wort312}).
Solving  first $N^{(R)}_k-1$ equations of system (\ref{rel11})  for $N^{(R)}_k-1$ columns
$a_k^\dagger$,  $N^{(ER)}_k-N^{(R)}_k+1\le k\le N^{(ER)}_k-1$, and substituting the
result into the last equation of system   (\ref{rel11})  we end up with the vector
relation including $\lambda_i$,
\begin{eqnarray}\label{rel22}
  &&
  \sum_{i=0}^{N^{(R)}_k-1} \Gamma_{i}  (b_i-\lambda_i
  a_i^\dagger)=0,
\end{eqnarray}
with some coefficients $\Gamma_i$ { expressed in terms of $\alpha_{jk}$ (we do not need
the exact expressions for $\Gamma_i$).}

Next,
multiplying  Eq.(\ref{rel22}) by $b_j^\dagger$, $0\le j\le N^{(R)}_k-1$, from the left
yields the system of $N^{(R)}_k$ scalar complex equations, which includes only the
vectors $b_j$, $ j=0,\dots,N^{(R)}_k-1$, (i.e., the elements of $\hat V$) and does not
depend on the elements of $W_{ER}^{(k)}$:
\begin{eqnarray}\label{bb1}
  \sum_{i=0}^{N^{(R)}_k-1} \Gamma_{i} (b^\dagger_j  b_i - \delta_{ij} |\lambda_j|^2) =0
  ,\;\; j=0,\dots,N^{(R)}_k-1 .
\end{eqnarray}
This equation can be written in the matrix form  by introducing the Gram matrix $B=\hat
V^\dagger \hat V \equiv
\{b^\dagger_j  b_i: i,j=0,\dots,  N^{(R)}_k-1\}$, the column-vector $\Gamma =
\{\Gamma_i: i=0,\dots,  N^{(R)}_k-1\}$ and  the diagonal matrix $\Lambda$  (\ref{LambdaM})
as follows:
\begin{eqnarray}\label{BLG}
  (B-\Lambda) \Gamma = 0.
\end{eqnarray}
We can consider Eq.(\ref{BLG})  as the linear system for the vector $\Gamma$; then its
compatibility condition  is Eq.~(\ref{detBLG}).  $\Box$

{\bf Proposition 2.}
In {\it Cases 1-3}, defined by Eqs.~(\ref{G1}), (\ref{G2}), and (\ref{G3}), $\lambda^2$ is
the minimal positive root of the polynomial equation  (\ref{detBLG}).

{\it Proof.}
From Eq.(\ref{rel11}), we have
\begin{eqnarray}\label{BLamAlp}
  B-\Lambda = \alpha \alpha^\dagger,\;\; \alpha=\{\alpha^*_{i,
    N^{(ER)}_k-N^{(R)}_k+1+ j}: i=0,\dots,
    N^{(R)}_k-1, j=0,\dots,
  N^{(R)}_k-2 \}.
\end{eqnarray}
The right hand side of Eq.~(\ref{BLamAlp}) is a Gram matrix and  therefore it
is non-negatively  definite. Therefore, the left hand side is also a nonnegatively
definite matrix.

First, we consider {\it Case 3}, Eq. (\ref{G3}).  In this case,
$\Lambda=\lambda^2 I$, where $I$ is the identity matrix.  The nonnegative definiteness
of $B-\Lambda$ means that  $\lambda^2$ does not exceed the minimal eigenvalue of
$B$. Since $\lambda^2\neq 0$,   nonnegative definiteness  of  $B-\Lambda$ also means
positive definiteness  of $B$.
Since $\lambda^2$ is among the  roots of polynomial equation  (\ref{detBLG}),
which is the characteristic equation for $B$ determining its  eigenvalues,
$\lambda^2$ is the minimal root of  (\ref{detBLG}) which  equals  the
minimal eigenvalue of $B$.

Now we turn to {\it Cases 1,2}. For simplicity, let $M_1$ include $j=0,\dots,
J_{M_1}-1< N^{(S)}_k-1$, $M_2$
include $j= J_{M_1},\dots,  N^{(S)}_k-1$ and  matrices $B$ and $\Gamma$ be in
the block forms
\begin{eqnarray}
  B=\left(
    \begin{array}{cc}
      B_{11}& B_{12} \cr
      B_{12}^\dagger & B_{22}
    \end{array}
  \right), \;\; \Gamma = \left(
    \begin{array}{c}
      \Gamma_1\cr
      \Gamma_2
    \end{array}
  \right),
\end{eqnarray}
where $B_{11}$, $B_{12}$, $B_{22}$  are, respectively,  $ J_{M_1} \times
J_{M_1}$, $ J_{M_1}\times (N^{(S)}_k - J_{M_1})$ and $(N^{(S)}_k - J_{M_1})
\times (N^{(S)}_k - J_{M_1})$ matrices, and
$\Gamma_1$, $\Gamma_2$ are vectors of, respectively, $J_{M_1}$ and $N^{(S)}_k
- J_{M_1}$ entries.

In {\it Case 1}, $\Lambda = {\mbox{diag}}(\Lambda_1,
\underbrace{0,\dots,0}_{N^{(S)}_k - J_{M_1}})$, $\Lambda_1=\lambda^2 I_1$,
$I_1$ is the identity matrix.
Then Eq.~(\ref{BLG}) yields
\begin{eqnarray}\label{Sh1}
  \Big((B_{11} - B_{12} B_{22}^{-1} B_{12}^\dagger) - \Lambda_1\Big) \Gamma_1 =0.
\end{eqnarray}
Solvability  of (\ref{Sh1}) for non-zero $\Gamma_1$ requires
\begin{eqnarray}\label{detSh1}
  \det\Big((B_{11} - B_{12} B_{22}^{-1} B_{12}^\dagger) - \Lambda_1\Big) =0.
\end{eqnarray}
This  is the characteristic  equation for determining the eigenvalues of
$(B_{11} - B_{12} B_{22}^{-1} B_{12}^\dagger)$, which is the Schur complement
of $B_{22}$. By the property of Schur complement,
\begin{eqnarray}
  \det(B - \Lambda) =\det B_{22}  \det (B_{11} - B_{12} B_{22}^{-1}
  B_{12}^\dagger-\Lambda_1),
\end{eqnarray}
the roots of (\ref{detSh1}) coincide with the roots of
(\ref{detBLG}).
Matrix $\Big((B_{11} - B_{12} B_{22}^{-1} B_{12}^\dagger) - \Lambda_1\Big) $
must be nonnegatively definite  by construction and, since $\lambda^2>0$,  $(B_{11}
- B_{12} B_{22}^{-1} B_{12}^\dagger)$ is positively definite; therefore $\lambda^2$ cannot
exceed the minimal eigenvalue of $( B_{11} - B_{12} B_{22}^{-1}
B_{12}^\dagger)$. Since  $\lambda^2$ is among the roots of polynomial equation
(\ref{detBLG}) and, consequently, among the  roots of Eq.(\ref{detSh1}),
$\lambda^2$ equals the minimal root of Eq.(\ref{detSh1}) which coincides with the minimal
eigenvalue of $(B_{11} - B_{12} B_{22}^{-1} B_{12}^\dagger)$. Therefore,
$\lambda^2$ is the minimal    root of polynomial equation  (\ref{detBLG}).

Similarly, in {\it Case 2}, $\Lambda = {\mbox{diag}}(
\underbrace{0,\dots,0}_{J_{M_1}}, \Lambda_2)$, $\Lambda_2=\lambda^2 I_2$,
$I_2$ is the identity matrix.   $\lambda^2$ is the minimal  eigenvalue of $(B_{22} -
B^\dagger_{12} B_{11}^{-1} B_{12})$ (Schur complement of $B_{11}$), which
coincides with the minimal root of polynomial
equation  (\ref{detBLG}). $\Box$

For relations (\ref{lambda12}),  we can rewrite Eq.~(\ref{LambdaM}) as
\begin{eqnarray}
  \Lambda={\mbox{diag}}\Big(\left|\frac{\mu_l}{\tilde s_l}\right|^2: j \in M_l,
  \;\;l=1,2\Big).
\end{eqnarray}
The parameters $\lambda_j$ and $\mu_l$  for  {\it Cases 1-3} are
given in Eqs.~(\ref{G1}) -- (\ref{G3}), where $\lambda$ is a real parameter.

We note that the constraints (\ref{G1})-(\ref{G3}) must be satisfied by the parameters
of the restoring unitary transformation $W_{ER}^{(k)}$. Therefore, restoring system
(\ref{Wort312zero}) must be extended by adding the appropriate constraint from the list
(\ref{G1})-(\ref{G3}).

\subsection{Analytical formulae for derivatives of objective function}
\label{Section:A2}
Particular cases when the derivative of the objective function can be expressed in terms
of shifts along the optimization parameters have been considered earlier, see Refs.
\cite{SBGIK,JKC,LFYYFZDM}. Here we derive the general formula for the first order
derivatives of the objective function where
each optimization parameter $\alpha_k$ from the list $\alpha=\{\alpha_1,\alpha_2\dots\}$
is introduced through the rotation operators
$R_a(\alpha_k) = e^{- i \frac{\alpha_k}{2} \sigma^{(a)}} = \cos\frac{\alpha_k}{2} - i
\sin\frac{\alpha_k}{2} \sigma^{(a)}$,
$a=x, y, z$.

In general, the objective  function as a function of the selected parameter $\alpha_k$
can be represented  in the form
\begin{eqnarray}\label{objf}
  L(\alpha_k) = \sum_{l=0}^{J_k} a_l^{(k)} L_l(\alpha_k),
\end{eqnarray}
where $a_l^{(k)}\in \{0,1\}$ {(this parameter indicates whether $L_l$ is
present in $L$)},   $L_l$ contains $l$ rotation operators depending on the
selected parameter
$\alpha_k$.  The parameters $a_l^{(k)}$ indicate whether $L_l$ is included  in $L$,
$J_k$ is the maximal number of rotation operators which include the parameter $\alpha_k$
in the term
$L_{J_k}$. Then, for a selected parameter $\alpha_k$,
the following Proposition holds:

{\bf Proposition 3.}  Let the objective function be  given in the form (\ref{objf}). Then its
derivative $\frac{dL}{d\alpha_k}$ can be expressed in terms of the
objective function $L$ with the parameter $\alpha_k$  shifted by $\pm\theta_j$, $j=1,\dots,
K_k$, $0\le \theta_j < 2\pi$:
\begin{eqnarray}\label{LL}
  \frac{\partial L(\alpha_k)}{\partial \alpha_k} = \sum_{j=1}^{K_k}\varkappa_j
  \Big(L(\alpha_k^{+\theta_j}) - L(\alpha_k^{-\theta_j})\Big),
\end{eqnarray}
where  $\alpha_k^{\pm \theta_j}=
\{\alpha_1,\dots,\alpha_{k-1},\alpha_k\pm \theta_j,\alpha_{k+1},\dots\}$.
Parameters $\varkappa_j$
satisfy the following linear algebraic system:
\begin{eqnarray}\label{eq1}
  a_l^{(k)} \Big(E_{l,n,0}-\frac{1}{2}\Big) &=&0 ,\;\;l=1,\dots,J_k,\;\;
  n=0,\dots,n_{max}^{(l)}=\left\lfloor \frac{ l-1}{2} \right\rfloor, \\\label{Eln0}
  E_{l,n,0} &=& 2\sum_{j=1}^{K_k}  \varkappa_j \cos^{l-2 n -
  1}\frac{\theta_j}{2}\sin\frac{\theta_j}{2},
\end{eqnarray}
where $K_k$ is the number of independent equations in system (\ref{eq1}) subject to
the constraint
\begin{eqnarray}
  \label{red}
  &&E_{l,n,0}  \equiv  E_{l',n',0}  \;\; {\mbox{if}} \;\; l-l'=2 (n - n').
\end{eqnarray}
In particular, if  $a_l^{(k)}=1$, $1\le l\le J_k$, then $K_k=J_k$ and system (\ref{eq1})
is equivalent to the system
\begin{eqnarray}\label{eq10}
  2\sum_{j=1}^{J_k}  \varkappa_j \cos^{l-
  1}\frac{\theta_j}{2}\sin\frac{\theta_j}{2}=\frac{1}{2}
  ,\;\;l=1,\dots,J_k.
\end{eqnarray}
{\it Proof.}
We can write the derivative of $L$  as follows:
\begin{eqnarray}\label{derL}
  \frac{\partial L(\alpha_k)}{\partial \alpha_k}  =\frac{1}{2} \sum_{l=1}^{J_k}
  a^{(k)}_l L_{l1}(\alpha_k),
\end{eqnarray}
where $ \frac{\partial L_l(\alpha_k)}{\partial \alpha_k} = \frac{1}{2}
L_{l1}(\alpha_k)$. For instance, if $L_1(\alpha_k) =A R_a(\alpha_k) B $ (where $A$ and
$B$ are some constant matrices, and $a=x, y, z$), then  $\displaystyle  \frac{\partial
L_1(\alpha_k)}{\partial \alpha_k} = - \frac{i}{2} A \sigma^{(a)}  R_a(\alpha_k)B$,
$L_{11}= - i  A \sigma^{(a)}  R_a(\alpha_k)B$. For $l>1$ expression $L_{l1}$ can be
written in a similar way. Since $R_a(\theta) = \cos\frac{\theta}{2} - i
\sin\frac{\theta}{2} \sigma^{(a)}$,
we also can write
\begin{eqnarray}\label{shiftL}
  L(\alpha_k+{\theta_j})  = \sum_{l=0}^{J_k}  a^{(k)}_l \sum_{m=0}^{l}
  \cos^{l-m}\frac{\theta_j}{2}   \sin^m\frac{\theta_j}{2} L_{lm}(\alpha_k),
\end{eqnarray}
where  $L_{lm}(\alpha_k)$ can be constructed similarly to $L_{l1}$.
Since $\cos x$ and $\sin x$ are, respectively, even and odd functions of their argument,
we can write (\ref{LL}) in view of (\ref{derL}) and (\ref{shiftL}) as
\begin{eqnarray}
  \frac{1}{2} \sum_{l=1}^{J_k}  a^{(k)}_l
  L^{(k)}_{l1}(\alpha_k)=2\sum_{j=1}^{K_k} \varkappa_j
  \sum_{l=1}^{J_k}  a^{(k)}_l \sum_{n=0}^{\lfloor (l-1)/2\rfloor}  \cos^{l-2
  n-1}\frac{\theta_j}{2}   \sin^{2 n +1}\frac{\theta_j}{2} L^{(k)}_{l,2 n+1}(\alpha_k),
\end{eqnarray}
where only odd powers of $\sin\frac{\theta_j}{2}$ remain.

Now, collecting coefficients ahead of $L^{(k)}_{l,2 n +1}$ and equating them to zero we
obtain the system
\begin{eqnarray}
  \label{eq40}
  &&
  a_l^{(k)} \left(E_{l,n,n} -\frac{1}{2} \delta_{n0}\right)=0 , \;\;
  n=0,\dots, \lfloor (l-1)/2\rfloor, \;\; l = 1, \dots, J_k,\\\nonumber
  && E_{l,n,n}=2\sum_{j=1}^{K_k}\varkappa_j\cos^{l-2n -1} \frac{\theta_j}{2}
  \sin^{2n+1}\frac{\theta_j}{2}.
\end{eqnarray}
Let us  derive system (\ref{eq1}) for a particular $l$ assuming $a^{(k)}_l\neq 0$.
If $n=0$, then system  (\ref{eq40})  yields
\begin{eqnarray}\label{00}
  E_{l,0,0}=\frac{1}{2},
\end{eqnarray}
which coincides with the equations in system (\ref{eq1}) for  $n=0$.
Since $\sin^2\beta = 1-\cos^2\beta$,
there are the following relations between  $\displaystyle E_{l , n,m}= 2 \sum_{j=1}^{K_k}
\varkappa_j
\cos^{l-2 n-1}\frac{\theta_j}{2}\sin^{2 m+1}\frac{\theta_j}{2} $:
\begin{eqnarray}\label{EE}
  E_{l , n,m} = E_{l,n,m-1 } - E_{l, n-1,m-1}, n=1,\dots,  n^{(l)}_{max}, \;\;
  m=1,\dots,n.
\end{eqnarray}
If $n=1$,  Eq.(\ref{eq40})  yields
\begin{eqnarray}\label{11}
  E_{l,1,1}=0.
\end{eqnarray}
This equation in view of relation (\ref{EE}) with $n=m=1$  and Eq.(\ref{00}) is
equivalent to
\begin{eqnarray}\label{10}
  E_{l,1,0}=\frac{1}{2},
\end{eqnarray}
which coincides with (\ref{eq1}) for $n=1$.

If $n=2$,  Eq.(\ref{eq40}) in view of (\ref{EE}) -- (\ref{10}) yields
\begin{eqnarray}\label{22}
  E_{l,2,2}\stackrel{(\ref{EE})}{=}E_{l,2,1} - E_{l,1,1} \stackrel{(\ref{11})}{=}
  E_{l,2,1} \stackrel{(\ref{EE})}{=}  E_{l,2,0} - E_{l,1,0}
  \stackrel{(\ref{10})}{=}E_{l,2,0} -\frac{1}{2} =0,
\end{eqnarray}
i.e.
\begin{eqnarray}\label{221}
  &&E_{l,2,m}= \frac{1}{2}\delta_{m0}  , \;\;m=0,1,2,
\end{eqnarray}
where  Eq.(\ref{221}) for $m=0$ coincides with (\ref{eq1}) for $n=2$.  We note
that only one
equation in system (\ref{221}) is  independent due to  set of equalities (\ref{22}).
By induction,  assume that the following system holds  for $n=s-1$:
\begin{eqnarray}\label{k1k1}
  E_{l,s-1,s-j-1}=\frac{\delta_{s-j-1,0}}{2},\;\; j=0,\dots,s-1,
\end{eqnarray}
where only one equation is   independent.
Then,  for $n=s$ using (\ref{EE}) together with (\ref{00}) --  (\ref{10}),
(\ref{221}), (\ref{k1k1})  we obtain
\begin{eqnarray}\label{kk}
  E_{l,s,s}&=&E_{l,s,s-1} - E_{l,s-1,s-1} =E_{l,s,s-1}= E_{l,s,s-2}-E_{l,s-1,s-2} =
  E_{l,s,s-2}=\dots =\\\nonumber
  &&  E_{l,s,0}- E_{l,s-1,0}= E_{l,s,0}-\frac{1}{2}=0,
\end{eqnarray}
i.e.
\begin{eqnarray}\label{kkj}
  E_{l,s,s-j}=\frac{\delta_{s-j,0}}{2},\;\; j=0,\dots,s.
\end{eqnarray}
By construction,  only one equation  in (\ref{kkj}) is independent.
Eq.(\ref{kkj})  for  $j=s=n$ coincides with Eq. (\ref{eq1}) where $n=0,\dots,
n^{(l)}_{max}$. Thus, system (\ref{eq1}) holds for all $a^{(k)}_l\neq 0$, $l=1,\dots,
J_k$. Constraint (\ref{red}) follows immediately  from the structure of $E_{l,n,0}$ given
in (\ref{Eln0}).

If all $a_l^{(k)}=1$, then the list of independent equations in system  (\ref{eq1}) can
be selected by setting  $n=0$   reducing (\ref{eq1})   to (\ref{eq10}).
$\Box$

We note that system (\ref{eq1}) (as well as system (\ref{eq10})) is
solvable because its  matrix reads
\begin{eqnarray}
  \left(
    \begin{array}{cccc}
      1 &\dots& 1\cr
      \cos\frac{\theta_1}{2} &\dots & \cos\frac{\theta_{K_k}}{2}\cr
      \cos^{K_k-1}\frac{\theta_1}{2} &\dots & \cos^{K_k-1}\frac{\theta_{K_k}}{2}
    \end{array}
  \right) {\mbox{diag}}(\sin\frac{\theta_1}{2}, \dots,  \sin\frac{\theta_{K_k}}{2}),
\end{eqnarray}
which is the Vandermonde matrix multiplied by the diagonal one and therefore is
non-degenerate provided all $\theta_j$ are distinct and non-zero.

\vspace{0.2cm}

Having derivatives of the objective function, we can calculate the new values of the
parameters $\alpha$:
\begin{eqnarray}\label{deralp}
  \alpha_k \to \alpha_k - \delta \frac{\partial L(\alpha)}{\partial \alpha_k} ,
\end{eqnarray}
where $\delta$ is some parameter  whose value affects the convergence rate of the
optimization algorithm.

Let all $a_j$ be zero except $a_1=1$, $K_1=1$. In this case,  only  Eq.(\ref{eq1})
with $l=1$ remains. If we  set $\theta_1=\pi$, then Eq. (\ref{eq1}) yields
$\varkappa_1=\frac{1}{4}$,  $L(\alpha_k^{-\pi}) = - L(\alpha_k^{+\pi})$, so that
Eq.(\ref{LL}) can be written as
\begin{eqnarray}\label{L1}
  \frac{dL}{d\alpha_k} = \frac{1}{2} L(\alpha_k^{+\pi}),
\end{eqnarray}
which coincides with the expression for the derivative of the objective function of this
type given in the literature~\cite{WSW}.

Let all $a_j$ be zero except $a_2=1$. In this case,  only  Eq.(\ref{eq1}) with $l=2$
remains. If we  set
$\theta_1=\frac{\pi}{2}$, then Eq. (\ref{eq1}) yields $\varkappa_1=\frac{1}{2}$ so that
Eq.(\ref{LL}) can be written as
\begin{eqnarray}\label{L2}
  \frac{dL}{d\alpha_k} = \frac{1}{2} \Big(L(\alpha_k^{+\pi/2}) - L(\alpha_k^{-\pi/2})\Big),
\end{eqnarray}
which coincides with the expression for the derivative of the objective function
given, for instance,  in Ref. \cite{LFYYFZDM}.

{\bf Remark.} Alternatively, to reduce the complexity of the derivative calculation, we
can  differentiate   Eq.(\ref{objf})  with respect to  parameter $\alpha_k$,
\begin{eqnarray}\label{objf2}
  \frac{\partial L(\alpha_k)}{\partial \alpha_k}  = \sum_{l=0}^{J_k} a_l^{(k)}
  \frac{\partial L_l(\alpha_k)}{\partial \alpha_k},
\end{eqnarray}
and treat each derivative $\frac{\partial L_l(\alpha_k)}{\partial \alpha_k}$ in the
right hand side separately
according to the above Proposition, i.e., introducing the parameter $K_k$ for each such
derivative and
expressing it in terms of  $L_l(\alpha_k \pm \theta_j)$, $j=1,\dots, K_k$. Collecting
all such shift-representations in
Eq.(\ref{objf2}) we obtain the shift-expression for the whole derivative $\frac{\partial
L}{\partial \alpha_k}$.

\end{document}